\documentclass[a4paper,11pt]{article}
\usepackage[dvipsnames]{xcolor}
\usepackage{jheppub}
\usepackage{mathtools}

\usepackage{booktabs}
\usepackage{array}
\usepackage{tikz}
\usetikzlibrary{arrows.meta,decorations.pathreplacing}

\newcommand{\MKK}{M_{\rm KK}}
\newcommand{\Gt}{\tilde\Gamma}
\newcommand{\Gk}{\Gamma_\kappa}
\newcommand{\cD}{\mathcal D}

\newcommand{\cP}{\mathcal P}
\newcommand{\cN}{\mathcal N}
\newcommand{\cO}{\mathcal O}
\newcommand{\cL}{\mathcal L}
\newcommand{\Gf}{\mathfrak G}

\newcommand{\tr}{\mathop{\rm tr}}
\newcommand{\psib}{\bar\psi}
\newcommand{\ls}{\ell_s}
\newcommand{\TTbar}{$T\bar T$}
\newcommand{\nn}{\nonumber}

\newcommand{\bS}{\mathcal S}
\newcommand{\bT}{\mathcal T}
\newcommand{\sM}{\mathsf M}
\newcommand{\sN}{\mathsf N}
\newcommand{\cA}{\mathcal A}

\newcommand{\rref}[1]{\hyperref[rule:#1]{(#1)}}
\title{A composite worldsheet axion in holographic QCD}

\author{Edwan Pr\'eau}
\affiliation{Institute for Theoretical Physics,\\ Utrecht University, 3584 CC Utrecht, The Netherlands}
\emailAdd{e.c.m.preau@uu.nl}

\abstract{We study the worldsheet theory of the confining string in the Witten--Yang--Mills holographic model at large 't~Hooft coupling $\lambda$, and identify its first massive excitations. Besides the two phonons, the fluctuations of the Green--Schwarz superstring at the tip of the cigar are massless Goldstone modes of the internal four-sphere, and massive bosons and fermions which all carry Kaluza--Klein charge. Massive excitations of the glue sector must therefore arise as bound states. A discrete symmetry of the static string forbids all vertices with an odd number of bosons, so that the interaction between two fermions near threshold is a contact term. We compute it from the type IIA Green--Schwarz action to fourth order in the fermions. It vanishes in all Kaluza--Klein charged channels, and is most attractive in the neutral pseudoscalar channel, which contains a narrow bound state with the quantum numbers of the worldsheet axion. Its decay into phonons is described by the coupling to the self-intersection density of the worldsheet. 
}

\begin{document}
\maketitle
\flushbottom

\section{Introduction and summary}\label{sec:intro}

String theory was born as a model of the strong interaction. The Veneziano amplitude~\cite{Veneziano:1968yb}, constructed to reproduce the linearly rising Regge trajectories of mesons, was soon recognised as the scattering amplitude of quantised relativistic strings~\cite{Nambu:1970,Nielsen:1970,Susskind:1970xm,Nambu:1974zz,Goto:1971ce}. With the discovery of asymptotic freedom~\cite{Gross:1973id,Politzer:1973fx}, Quantum Chromodynamics (QCD) replaced this picture as the theory of hadrons, and string theory was reinterpreted as a candidate theory of quantum gravity~\cite{Scherk:1974ca,Yoneya:1974jg}. The stringy picture of hadrons did not disappear, however. Confinement suggests that the chromoelectric flux between colour charges is squeezed into tubes, which behave as strings at distances large compared with their width~\cite{Nambu:1974zg,Wilson:1974sk}. 't~Hooft's large-$N$ expansion~\cite{tHooft:1973alw} made this sharper: the planar diagrams of an $SU(N)$ gauge theory are organised like the worldsheets of a string theory with coupling $1/N$, which suggests that, at least at large $N$, QCD admits a dual description as a weakly coupled string theory.

The AdS/CFT correspondence~\cite{Maldacena:1997re,Gubser:1998bc,Witten:1998qj} provided the first concrete examples of such dualities for conformal cousins of QCD, and soon after, string duals of confining gauge theories~\cite{Witten:1998zw,Polyakov:1997tj}. In these models a Wilson loop is computed by a fundamental string ending on the boundary~\cite{Maldacena:1998im,Rey:1998ik}, and the area law arises because the string is pushed towards the infrared end of the geometry, where the warp factor has a non-zero minimum~\cite{Kinar:1998vq,Sonnenschein:2000qm}. The confining flux tube of the gauge theory is then literally a fundamental string sitting at the bottom of the geometry, which realises the original stringy picture of hadrons in a controlled setting (see~\cite{Sonnenschein:2016pim} for a review).

The simplest top-down model of this type was proposed by Witten in \cite{Witten:1998zw}. The model considers $N$ D4-branes wrapped on a circle of radius $1/\MKK$, with antiperiodic boundary conditions for the fermions. These boundary conditions break supersymmetry, as they give tree-level masses of order $\MKK$ to the fermions and loop-level masses to the adjoint scalars, so that below $\MKK$ the theory flows to four-dimensional pure Yang--Mills theory. In the near-horizon limit the circle shrinks smoothly at a finite radial position, the tip of a cigar-shaped geometry. The resulting background reproduces confinement with an area law and a mass gap~\cite{Witten:1998zw,Kruczenski:2003uq}, a discrete glueball spectrum~\cite{Csaki:1998qr,Brower:2000rp}, a first-order deconfinement transition at $T_c=\MKK/2\pi$~\cite{Witten:1998zw,Aharony:2006da}, and the expected $\theta$-dependence at large $N$~\cite{Witten:1998uka}. Adding flavour D8-branes gives the Witten--Sakai--Sugimoto (WSS) model~\cite{Sakai:2004cn,Sakai:2005yt}, with chiral symmetry breaking, a realistic meson spectrum and baryons as instantons~\cite{Hata:2007mb} (see~\cite{Rebhan:2014rxa} for a review). We refer to the glue sector of the model as the Witten--Yang--Mills (WYM) model. Its well-known limitation is that the Kaluza--Klein (KK) modes on the circle never decouple, as a unique scale $\MKK$ controls both the mass of the four-dimensional hadrons and that of the KK modes. In other words, in the regime where the low energy four-dimensional Yang-Mills description becomes non-trivial, the extra dimension of the model is already probed by the degrees of freedom. 

In parallel with these holographic developments, an effective approach to the dynamics of long confining strings was introduced. A long string breaks the translations transverse to it, and its low-energy dynamics is that of the corresponding Goldstone bosons, the \emph{phonons}, with an action constrained by the non-linearly realised Lorentz symmetry of the bulk~\cite{Luscher:1980fr,Luscher:1980ac,Polchinski:1991ax,Luscher:2004ib,Meyer:2006qx,Aharony:2009gg,Aharony:2010db,Aharony:2010cx,Dubovsky:2012sh,Aharony:2013ipa}. The leading terms are those of the Nambu--Goto (NG) action, and the first correction that is not fixed by the NG action, the Polchinski--Strominger (PS) term~\cite{Polchinski:1991ax}, is still universal (see~\cite{Brandt:2016xsp} for a review). For a closed string of length $R$, these results organise the spectrum as an expansion in $\ls/R$, with $\ls$ the string length.

The spectrum of closed flux tubes winding a spatial circle of length $R$ (\emph{torelons}) has also been computed on the lattice with high precision, for strings down to lengths of order the confinement scale~\cite{Juge:2002br,Teper:2009uf,Athenodorou:2010cs,Athenodorou:2017cmw,Athenodorou:2024loq}. A striking outcome is that the light-cone quantisation of the bosonic NG string in $D=4$, first given by Goddard, Goldstone, Rebbi and Thorn (GGRT)~\cite{Goddard:1973qh}, describes the ground state and many excited states remarkably well even at $R\approx2\ls$, where the $\ls/R$ expansion does not converge. Understanding this from the theoretical side became an important motivation for the effective-string  program.

In this context, Dubovsky, Flauger and Gorbenko (DFG) observed that the worldsheet theory of a long string is approximately integrable at low energies: the NG part of the phonon $S$-matrix is a pure phase shift, which is equivalent to a \TTbar{} deformation of free bosons~\cite{Dubovsky:2012wk,Zamolodchikov:2004ce,Smirnov:2016lqw,Cavaglia:2016oda}, and particle production starts only at higher order. They used this to compute the finite-volume spectrum with the Thermodynamic Bethe Ansatz (TBA), taking the infinite-volume phase shifts as input~\cite{Dubovsky:2013gi,Dubovsky:2014fma}. This reproduces the lattice spectrum in $D=4$ very well, with one exception: an anomalous level in the pseudoscalar sector, which they explained by a massive pseudoscalar resonance on the worldsheet. This \emph{worldsheet axion} couples to phonon pairs through the self-intersection density of the worldsheet~\cite{Polyakov:1986cs}. The fit to the $SU(3)$ data gives mass $m_a\simeq1.85\,\ls^{-1}$ and coupling $Q\simeq0.38$, close to the value $Q=\sqrt{7/16\pi}\simeq0.373$ singled out by integrability at one loop~\cite{Dubovsky:2015zey}; see also~\cite{Cooper:2014noa,Chen:2018keo} and the bootstrap studies~\cite{EliasMiro:2019kyf,Gaikwad:2023hof}. A recent lattice study of about 35 torelon states in $SU(3)$, $SU(5)$ and $SU(6)$ confirmed this picture~\cite{Athenodorou:2024loq}: all observed states are described by two phonons and the axion, the axion--phonon and axion--axion interactions are well approximated by \TTbar{} dressing, and the second excited scalar level is interpreted as two axions at rest, with energy close to $2m_a$ and a weakly repulsive interaction. No other sharp resonance is seen up to excitation energies of about $4$--$5\,\ls^{-1}$.

The origin of the axion has so far been puzzling from the point of view of holographic models\footnote{We should note here the recent work \cite{Acharya:2025xxx}, which proposes an axion candidate in the context of $\cN=1$ SYM models with bulk duals constructed from extra dimensions with $G_2$ holonomy.}. In this paper, we investigate these features from the string side of the holographic correspondence, in the WYM model. As emphasised in~\cite{Dubovsky:2014fma}, there is a priori an obstacle to any quantitative comparison: in units of the confining scale $\MKK$, the WYM confining string tension $\sigma_s$ is proportional to the 't~Hooft coupling $\lambda$ \cite{Gross:1998gk,Kruczenski:2003uq,Sakai:2004cn}. In the regime $\lambda\gg 1$ where the supergravity description is reliable, the string scale is therefore parametrically above the scale of all worldsheet masses (which are of order $\MKK$), which is unlike lattice results. On the other hand, this large string tension also means that the worldsheet interactions are small, of order $\lambda^{-1}$, which makes the analysis of the WYM string spectrum tractable at large $\lambda$. In this regime, we show that, although a precise quantitative comparison with the lattice is indeed out of reach, an important qualitative feature of the spectrum is recovered: the presence of a unique axionic resonance as the first gapped state that couples to the worldsheet phonons.

\subsection{Approach and main results}

We now summarize the approach and main results of this paper. We work with the Green--Schwarz (GS) superstring at the tip of the WYM cigar, in static gauge. At quadratic order the worldsheet theory is free~\cite{Bigazzi:2004ze,Bigazzi:2022gal,Bigazzi:2023oqm}. Besides the two phonons it contains two cigar bosons of mass $\MKK$, four massless Goldstone bosons of the internal $S^4$, and eight GS fermions of mass $\MKK/2$. None of the massive fields can be the axion: they all carry KK charge, i.e.\ momentum around the KK circle. A KK-neutral massive state that couples to the phonons must therefore be a bound state. Our main results are the following:
\begin{enumerate}
\item \emph{Selection rules.} A rotation by $\pi$ in the four planes transverse to the string is a symmetry of the gauge-fixed worldsheet theory, under which every bosonic fluctuation is odd and the fermions are even. As a consequence, all cubic vertices with an odd number of bosons vanish identically. In particular, the fermions cannot emit or absorb a single boson.
\item \emph{Threshold interactions.} Exploiting Wulff's result for the GS action to quartic order in the GS fermions $\Theta$~\cite{Wulff:2013kga}, we show how it generates a non-relativistic contact interaction $v\,\delta(\sigma_1-\sigma_2)$ between two fermions at rest, where the coupling $v$ is a matrix in the internal labels of the pair. It vanishes identically in all KK-charged channels. It is found to be attractive in the KK-neutral, $SO(4)$-singlet, pseudoscalar channel, for which the coupling is $v_B=-5x/6$, with $x \equiv \MKK^2/\sigma_s = \cO(\lambda^{-1})$, the parameter which controls worldsheet interactions.
\item \emph{The axion.} In one spatial dimension any attraction binds (see the reviewed argument in appendix \ref{app:boundstates}). The pseudoscalar channel therefore contains a bound state $a$. The mass of the bound state is just below the two-fermion threshold, $M_a = \MKK - E_B$, with the binding energy $E_B=25x^2\MKK/288$. It is the only KK-neutral state below that threshold which couples to phonon pairs, and its coupling to them is verified to take the expected form of the worldsheet axion coupling \cite{Dubovsky:2015zey}, with coupling constant $Q$ and decay rate $\Gamma_a$ given by
\begin{equation}
Q=\frac{\sqrt{15}}{12}\,m_a\ls\,,\qquad \frac{\Gamma_a}{m_a}=\frac{5}{384}\,x^3\,.
\end{equation}
The axion is thus a narrow resonance at large $\lambda$. The ratio $Q/(m_a\ls)=\sqrt{15}/12\simeq0.32$ does not depend on $\lambda$, and is within a factor $1.6$ of the lattice value $0.20$.
\item \emph{Comparison with the lattice.} Matching the axion mass to the lattice requires $\lambda\simeq12$, i.e.\ $x\simeq3.4$ (see below~\eqref{eq:EB}), outside the controlled regime, where the leading-order binding energy is comparable with $\MKK$. We discuss what the composite nature of the axion implies for Yang--Mills theory, in particular that the continuum of its constituents should lie well above $m_a$.
\end{enumerate}

This paper is organized as follows.
Section~\ref{sec:setting} reviews the WYM background, the string at the tip and its symmetries. Section~\ref{sec:worldsheet} sets up the worldsheet theory: the quadratic spectrum and the GS action to order $\Theta^4$. Section~\ref{sec:axion} classifies the two-fermion states, computes the threshold interaction and the bound state, and derives its coupling to the phonons, which it compares with the lattice. Section~\ref{sec:outlook} contains a discussion and outlook. The appendices collect conventions and the technical details for the various calculations.

\section{Holographic setting}\label{sec:setting}

In this section, we describe the holographic setting analyzed in this work. We review the construction of the Witten background which corresponds to the WYM vacuum, and the closed string configuration that describes a boundary torelon. In particular, the symmetries preserved by the introduction of the string are summarized. 

\subsection{The Witten background}\label{sec:background}
The WYM model is the near-horizon geometry of $N$ D4-branes extended along $x^\mu$ ($\mu=0,\dots,3$) and wrapped on a circle parametrised by $x^4\sim x^4+2\pi/\MKK$, on which the fermions are antiperiodic~\cite{Witten:1998zw}. In string frame, the type IIA background reads~\cite{Witten:1998zw,Kruczenski:2003uq}
\begin{gather}
ds^2=\Big(\frac uR\Big)^{3/2}\Big(\eta_{\mu\nu}dx^\mu dx^\nu+f(u)\,(dx^4)^2\Big)+\Big(\frac Ru\Big)^{3/2}\Big(\frac{du^2}{f(u)}+u^2d\Omega_4^2\Big),\label{eq:witten-metric}\\
f(u)=1-\frac{u_{\rm KK}^3}{u^3}\,,\qquad e^\phi=g_s\Big(\frac uR\Big)^{3/4},\qquad F_4=\frac{3R^3}{g_s}\,\omega_4\,,\qquad R^3=\pi g_sN\alpha'^{3/2}\,,\label{eq:witten-fields}
\end{gather}
where $\eta_{\mu\nu}={\rm diag}(-1,1,1,1)$, $d\Omega_4^2$ and $\omega_4$ are the line element and volume form of the unit four-sphere, $\phi$ is the dilaton and $F_4$ the field strength of the RR three-form. $g_s$ is the string coupling and $\alpha'$ the Regge slope of the fundamental string. The radial coordinate ends at $u=u_{\rm KK}$, where the $x^4$ circle shrinks, and the geometry is smooth there only if
\begin{equation}
\MKK=\frac32\,\frac{u_{\rm KK}^{1/2}}{R^{3/2}}\,.
\end{equation}
The $(u,x^4)$ plane is therefore a cigar, whose tip $u=u_{\rm KK}$ is the infrared end of the geometry. The four-dimensional 't~Hooft coupling at the scale $\MKK$ is $\lambda=g_{\rm YM}^2N$, with $g_{\rm YM}^2=2\pi g_s\sqrt{\alpha'}\MKK$~\cite{Kruczenski:2003uq,Sakai:2004cn}.\footnote{This convention for $\lambda$ is half the one used in~\cite{Bigazzi:2022gal,Bigazzi:2023oqm}.} 

It is convenient to measure lengths in units of the curvature radius at the tip, $L\equiv(R^3u_{\rm KK})^{1/4}$. With $v=u/u_{\rm KK}$, rescaled coordinates $\hat x^\mu=x^\mu(u_{\rm KK}/R)^{3/4}/L$, and $\theta=\frac32\hat x^4$, the metric becomes $L^2$ times
\begin{equation}\label{eq:metric-units}
ds^2=v^{3/2}\Big(\eta_{\mu\nu}d\hat x^\mu d\hat x^\nu+\tfrac49f(v)\,d\theta^2\Big)+\frac{dv^2}{v^{3/2}f(v)}+v^{1/2}d\Omega_4^2\,,
\end{equation}
with $f(v)=1-v^{-3}$ and $\theta\sim\theta+2\pi$.
In these \emph{tip units}, which we use from now on and in which we drop the hats, the KK mass is $\MKK=3/2$, and the tension of a fundamental string at the tip is
\begin{equation}\label{eq:T}
T=\frac{L^2}{2\pi\alpha'}=\frac{\lambda}{6\pi}\,.
\end{equation}
The dilaton and four-form enter only through the combination $e^\phi F_{6789}=3v^{-1/4}$, written in the orthonormal frame on $S^4$. 

Restoring units, the physical string tension is 
\begin{equation}\label{eq:sigma}
\sigma_s=\frac{1}{2\pi\alpha'}\Big(\frac{u_{\rm KK}}{R}\Big)^{3/2}=\frac{2}{27\pi}\,\lambda\,\MKK^2\,,
\end{equation}
and worldsheet interactions are controlled by the parameter
\begin{equation}
\label{defx} x\equiv\frac{\MKK^2}{\sigma_s}=\frac{27\pi}{2\lambda} \,.
\end{equation}

In the following, our focus will be on the near-tip region ($1-v\ll 1$) of the geometry \eqref{eq:metric-units}. Calling $\rho$ the proper distance from the tip in the $(v,\theta)$ plane, the metric takes the form of a warped product,
\begin{gather}
ds^2=A(\rho)^2\eta_{\mu\nu}dx^\mu dx^\nu+d\rho^2+C(\rho)^2d\theta^2+D(\rho)^2d\Omega_4^2\,,\label{eq:warped}\\
A=v^{3/4}\,,\qquad C=\tfrac23\,v^{3/4}f(v)^{1/2}\,,\qquad D=v^{1/4}\,,\qquad \rho(v)=\int_1^v\frac{dv'}{v'^{3/4}f(v')^{1/2}}\,.
\end{gather}
Near the tip, inverting $\rho(v)$ gives
\begin{gather}
v=1+\tfrac34\rho^2-\tfrac{3}{32}\rho^4+\cO(\rho^6),\qquad A=1+\tfrac{9}{16}\rho^2-\tfrac{63}{512}\rho^4+\cO(\rho^6),\nn\\
C=\rho-\tfrac14\rho^3+\cO(\rho^5),\qquad D=1+\tfrac3{16}\rho^2+\cO(\rho^4)\,,\nn
\end{gather}
and $\phi-\phi_0=\frac{9}{16}\rho^2+\dots$, with $\phi_0$ the dilaton at the tip. The coefficient of $\rho^3$ in $C$ shows that the cigar has Gaussian curvature $K=3/2$ at the tip. 

In the following, we use orthonormal frame indices $a,b,\ldots\in\{0,\dots,9\}$, with $0,\dots,3$ along $x^\mu$, $4,5$ along $(y^4,y^5)$, and $6,\dots,9$ on $S^4$, where
\begin{equation}
	\label{cacg} y^4+iy^5\equiv\rho\,e^{i\theta}\,, 
\end{equation}
are Cartesian coordinates on the cigar. At the tip and in these coordinates, the non-vanishing components of the Riemann tensor are
\begin{gather}
R_{\mu4\nu4}=R_{\mu5\nu5}=-\tfrac98\,\eta_{\mu\nu},\qquad R_{4545}=\tfrac32,\nn\\
R_{4I4J}=R_{5I5J}=-\tfrac38\,\delta_{IJ},\qquad R_{IJKL}=\delta_{IK}\delta_{JL}-\delta_{IL}\delta_{JK}\,,\label{eq:riemann}
\end{gather}
with $I,J,K,L\in\{6,\dots,9\}$ and the sign convention $R_{abab}>0$ on a sphere. One checks directly that the string-frame type IIA equations,
\begin{equation}\label{eq:einstein}
R_{ab}+2\nabla_a\nabla_b\phi=\frac{e^{2\phi}}{12}F_{acde}F_b{}^{cde}-\frac{e^{2\phi}}{96}\,\eta_{ab}F^2\,,\qquad \Box\phi-2(\partial\phi)^2=\frac{e^{2\phi}}{96}F^2\,,
\end{equation}
are satisfied at the tip with $e^\phi F_{6789}=3$ and $\Box\phi=9/4$ (in tip units).

\subsection{The torelon}\label{sec:torelon-setup}
A fundamental string extended along $x^1$ at fixed $\rho$ has energy per unit length $TA(\rho)^2$, which is minimal at the tip. The static string at $\rho=0$ is therefore a solution, and it is the holographic dual of the confining flux tube, with tension $\sigma_s=T$ in tip units~\cite{Witten:1998zw,Kinar:1998vq}. Its worldsheet is flat and totally geodesic, and the string sits at an arbitrary point $\hat n_0$ of $S^4$. A \emph{torelon} is a closed flux tube winding a spatial circle of the gauge theory, $x^1\sim x^1+R$. In the bulk it is described by a closed string winding the $x^1$ circle at the tip. 

Note that the bulk fermions, and therefore the GS fermions on the string, can be periodic or antiperiodic around $x^1$. The two choices differ in an important way. With antiperiodic fermions, the bulk admits a second solution, obtained from~\eqref{eq:witten-metric} by exchanging the roles of $x^1$ and $x^4$, in which the $x^1$ circle shrinks. It dominates for $R<2\pi/\MKK$~\cite{Witten:1998zw,Aharony:2006da}, so that the torelon disappears below this length scale. This is the spatial counterpart of the deconfinement transition at $T_c=\MKK/2\pi$, and the analogue of the lattice statement that torelons exist only for $R>1/T_c$. Indeed, by a Euclidean rotation the torelon of length $R$ is the string winding a thermal circle of length $R$, whose semiclassical quantisation in the WYM background was carried out in~\cite{Bigazzi:2022gal,Bigazzi:2023oqm}. With periodic fermions the $x^1$ circle cannot shrink\footnote{A disc filling the circle admits a spin structure only if the fermions are antiperiodic around its boundary (a $2\pi$ rotation acts as $-1$ on spinors). A geometry where the circle shrinks with periodic boundary conditions would therefore contain a defect, which is absent in our setup (such defects, involving orientifold planes, are discussed in~\cite{McNamara:2019rup}). }, and the torelon exists for all $R$. Since four-dimensional Yang--Mills theory has no fermions, the two choices differ only by KK-sector effects. The choice does not affect the infinite-volume results of this paper.

\begin{table}[h]
	\centering\small
	\setlength{\tabcolsep}{5pt}
	\begin{tabular}{lllll}
		\toprule
		directions & coordinates & frame indices & role & worldsheet field\\
		\midrule
		time, string axis & $x^0,x^1$ & $0,1$ & worldsheet (static gauge) & --\\
		transverse space & $x^2,x^3$ & $2,3$ ($i,j$) & flat, unbroken $SO(2)$ & phonons $X^i$\\
		cigar & $y^4,y^5$ & $4,5$ & KK circle, confinement & cigar bosons $y^4,y^5$\\
		four-sphere & $z^I$ & $6,\dots,9$ ($I,J$) & $SO(5)$ R-symmetry & $S^4$ modes $z^I$\\
		\bottomrule
	\end{tabular}
	\caption{Coordinates of the WYM background near the tip and the corresponding worldsheet fields of the static string along $x^1$. Frame indices run over $a,b,\ldots\in\{0,\dots,9\}$; $\mu,\nu\in\{0,\dots,3\}$.}
	\label{tab:coords}
\end{table}

Table~\ref{tab:coords} summarises the normal coordinates used to describe the WYM background, and the corresponding worldsheet fields. In the following, we consider the static gauge for the worldsheet coordinates $\sigma^\alpha=(t,\sigma)$, which identifies them with the background coordinates $(x^0,x^1)$. The fluctuations of the string are then purely transverse, including the \emph{phonons} $X^i$ ($i=2,3$), the \emph{cigar bosons} $y^4,y^5$, and Riemann normal coordinates $z^I$ on $S^4$ around $\hat n_0$.

\subsection{Symmetries}\label{sec:symmetries}
The static string preserves the following symmetries of the background:
\begin{itemize}
\item Poincar\'e symmetry $ISO(1,1)$ along the worldsheet. On the torelon of size $R$, the longitudinal momentum $P^1$, associated with translations along $x^1$, takes discrete values $P^1=2\pi q/R$, $q\in\mathbb Z$.
\item Rotations in the transverse $(x^2,x^3)$ plane, $SO(2)_\perp$, with generator $J$ (the spin of a flux-tube state).
\item Rotations of the cigar plane, $U(1)_\theta$, with generator $n$. This is momentum around the KK circle, i.e.\ \emph{KK charge}.
\item The subgroup $SO(4)\cong SU(2)\times SU(2)$ of the $SO(5)$ isometry of $S^4$ that fixes $\hat n_0$. The string breaks $SO(5)$ to $SO(4)$, and the $z^I$ are the corresponding Goldstone modes.
\end{itemize}
On spinors a rotation by an angle $\varphi$ in the $(a,b)$ plane acts as $\exp(\frac\varphi2\Gamma^{ab})$, so that
\begin{equation}
\label{Jn} J=\frac i2\Gamma^{23}\quad,\quad n=\frac i2\Gamma^{45}\,,
\end{equation}
and the $SO(4)$ generators are $\frac i2\Gamma^{IJ}$ (see the gamma-matrix conventions in appendix~\ref{app:conventions}).

\paragraph{Discrete symmetries.}
Flux-tube states are labelled by their spin $|J|$ and by two parities: $P_\perp$, a reflection of one transverse direction, $x^2\to-x^2$, and $P_\parallel$, the reflection of the string axis, $x^1\to-x^1$~\cite{Athenodorou:2010cs}. Neither is a symmetry of the WYM background on its own. The quickest way to see this is to lift to M-theory, as detailed in appendix~\ref{app:symmetries}. There we explain that, because of the M-theory Chern--Simons coupling, a reflection is a symmetry only when accompanied by an appropriate internal reflection. Table~\ref{tab:discrete} lists the resulting symmetries, with details provided in appendix~\ref{app:symmetries}.
\begin{table}[h]
\centering\footnotesize
\setlength{\tabcolsep}{4pt}
\begin{tabular}{lllll}
\toprule
symmetry & bulk realisation & M-theory map & on GS spinors & on $y$\\
\midrule
$P_\perp$ & $x^2\to-x^2$, $\theta\to-\theta$ & rotation by $\pi$ in $(x^2,y^5)$ & $\Gamma^2\Gamma^5$ & $y^5\to-y^5$\\
$P_\parallel$ & $x^1\to-x^1$, $x^{10}\to-x^{10}$ & rotation by $\pi$ in $(x^1,x^{10})$ & $\Gamma^1\Gamma_{11}$, $\sigma\to-\sigma$ & --\\
$R$ & $z^6,\theta,x^{10}$ reflected & three reflections & $\Gamma^6\Gamma^5\Gamma_{11}$ & $y^5\to-y^5$\\
$(-1)^{N_{\rm bos}}$ & $\pi$-rotation in $(23),(45),(67),(89)$ & -- & $\Gamma^{23}\Gamma^{45}\Gamma^{67}\Gamma^{89}$ & $y\to-y$\\
\bottomrule
\end{tabular}
\caption{Discrete symmetries of the static string at the tip. $P_\perp$ and $P_\parallel$ are the transverse and longitudinal parities of flux-tube states; $R$ is an additional reflection under which the phonons are even. The last line, boson parity, is an element of the continuous symmetry group. In type IIA language $P_\parallel=\Omega\circ I_1$, the reflection of $x^1$ combined with worldsheet orientation reversal.}
\label{tab:discrete}
\end{table}

The last line of table~\ref{tab:discrete} deserves a comment. A rotation by $\pi$ in each of the four planes $(x^2,x^3)$, $(y^4,y^5)$, $(z^6,z^7)$ and $(z^8,z^9)$ is an element of $SO(2)_\perp\times U(1)_\theta\times SO(4)$. It fixes the string and flips the sign of all eight transverse bosonic fluctuations. We show in Sec.~\ref{sec:cubic} that it acts as $-1$ on the physical GS fermions. Combined with fermion number, it is therefore \emph{boson parity} $(-1)^{N_{\rm bos}}$, with $N_{\rm bos}$ the number of bosonic quanta.

\paragraph{KK sector and glue sector.}
States that carry KK charge $n\neq0$, or that transform non-trivially under $SO(5)$, have no counterpart in pure Yang--Mills theory; we call them the \emph{KK sector}. For states on a string, the $SO(5)$ singlets are the $SO(4)$ singlets whose wavefunction on the collective coordinate $\hat n_0\in S^4$ is constant. We call a state \emph{KK-neutral} if it has $n=0$ and is an $SO(4)$ singlet. The phonons are KK-neutral and even under $R$, so only KK-neutral, $R$-even states can appear in phonon--phonon scattering. Whether $R$ acts trivially on the Yang--Mills sector will not matter below.

\section{The worldsheet theory}\label{sec:worldsheet}

This section presents the worldsheet theory for the superstring sitting at the tip of the WYM background geometry. The general form of the action is given by the superspace version of the Nambu-Goto action, together with a Wess-Zumino term (see equation \eqref{eq:action} below). The worldsheet fields correspond to the target superspace coordinates $(X^m(t,\sigma),\Theta(t,\sigma))$, with $X^m$ and $\Theta$ the bosonic and fermionic coordinates, respectively, and $(t,\sigma)$ the worldsheet coordinates.   
We will first review the results of \cite{Bigazzi:2004ze,Bigazzi:2022gal,Bigazzi:2023oqm} for the action at quadratic order in the fields, before presenting the form it takes up to order $\Theta^4$, for which we use Wulff's results \cite{Wulff:2013kga}. As will be clear later, the order $\Theta^4$ terms are necessary to investigate the presence of fermion bound-states on the worldsheet.

\subsection{The Green--Schwarz string}\label{sec:GS}
Since the Witten background is supported by Ramond--Ramond (RR) flux, we use the Green--Schwarz (GS) formulation of the superstring~\cite{Green:1983wt}, in which the worldsheet fermions are target-space spinors and couple directly to the RR fields. The GS string maps the worldsheet into type IIA superspace, with bosonic coordinates $X^m$ and a 32-component Majorana spinor $\Theta=\theta^1+\theta^2$, the sum of two Majorana--Weyl spinors of opposite chirality, $\Gamma_{11}\theta^{1,2}=\pm\theta^{1,2}$. Our notation for spinor bilinears is such that (see appendix~\ref{app:conventions})
\begin{equation}
\label{TXT} \Theta X\Theta'\equiv\Theta^TCX\Theta'\,,
\end{equation}
with $C$ the charge-conjugation matrix. In Nambu--Goto form the action is 
\begin{equation}\label{eq:action}
S_{\rm GS}=-T\int d^2\sigma\Big[\sqrt{-\det G_{\alpha\beta}}-\tfrac12\varepsilon^{\alpha\beta}B_{\alpha\beta}\Big],\qquad G_{\alpha\beta}=E_\alpha{}^aE_\beta{}^b\eta_{ab}\,,
\end{equation}
where $T$ is the string tension given by \eqref{eq:T}, $E^a$ is the bosonic supervielbein and $B$ the NSNS two-form superfield, both pulled back to the worldsheet (see the superspace definitions in appendix~\ref{app:conventions}). Our conventions are such that $\varepsilon^{01}=1$. The superfields have to obey the superspace torsion constraints~\eqref{eq:torsion-constraints}, which can be imposed consistently only if the background solves the type IIA supergravity equations~\cite{Grisaru:1985fv}.

The action \eqref{eq:action} has a local fermionic symmetry, $\kappa$-symmetry,
\begin{equation}\label{eq:kappa}
\delta_\kappa\Theta=(1+\Gamma)\kappa(\sigma)\,,\qquad \Gamma=\frac{1}{2\sqrt{-G}}\,\varepsilon^{\alpha\beta}E_\alpha{}^aE_\beta{}^b\Gamma_{ab}\Gamma_{11}\,,\qquad \Gamma^2=1\,,\quad \tr\,\Gamma=0\,,
\end{equation}
which removes half of the components of $\Theta$ (without it, 16 real fermionic degrees of freedom would propagate against 8 bosonic ones). As stated above, we fix the worldsheet reparametrisations by choosing the static gauge, $X^0=t$, $X^1=\sigma$. On the static string at the tip, $\Gamma$ in \eqref{eq:kappa} then reduces to the constant matrix $\Gamma^{01}\Gamma_{11}$, as in~\cite{Bigazzi:2023oqm}, and we fix $\kappa$-symmetry by\footnote{The second form of $\Gamma_\kappa$ in \eqref{eq:kgauge} shows that the physical $\Theta$ is a chiral spinor of the transverse $SO(8)$ of negative chirality.}
\begin{equation}\label{eq:kgauge}
\Gk\Theta=-\Theta\,,\qquad \Gk\equiv\Gamma^{01}\Gamma_{11}=\Gamma^{23456789}\,.
\end{equation}

\subsection{Quadratic action and spectrum}\label{sec:spectrum-quad}
Expanding~\eqref{eq:action} to quadratic order in the fluctuations around the string at the tip gives a free theory~\cite{Bigazzi:2004ze,Bigazzi:2022gal,Bigazzi:2023oqm}. For bosonic fields, and with the warped metric~\eqref{eq:warped}, the quadratic Lagrangian is
\begin{equation}\label{eq:NGquad}
\cL_{\rm NG}=-T\Big[A(\rho)^2+\tfrac12\,\partial X\cdot\partial X+\tfrac12\,\partial y\cdot\partial y+\tfrac12\,\partial z\cdot\partial z\Big]+\dots,\qquad A^2=1+\tfrac98\rho^2+\dots,
\end{equation}
with $\rho^2=(y^4)^2+(y^5)^2$ and $\partial X\cdot\partial X=\eta^{\alpha\beta}\partial_\alpha X^i\partial_\beta X^i$. The only potential is the energy per unit length $TA(\rho)^2$, which gives the cigar bosons the mass\footnote{Covariantly, for a flat and totally geodesic worldsheet, the mass matrix of the transverse fluctuations is $m^2_{ab}=-\eta^{\alpha\beta}R_{\alpha a\beta b}$, which reproduces this value with~\eqref{eq:riemann}.}
\begin{equation}
\label{my} m_y=\MKK\,.
\end{equation}
The cigar bosons are charged under KK rotations, with eigenstates given by the complex combinations 
\begin{equation}
\label{ypm} y_\pm\equiv(y^4\pm iy^5)/\sqrt2\,,
\end{equation}
which carry KK charge $n=\pm1$.

On the other hand, the phonons are massless, as they are the Goldstone bosons of the broken translations. Likewise, the sphere coordinates $z^I$ have no potential,\footnote{Note that, in two dimensions, this model is asymptotically free and has a non-perturbative mass gap~\cite{Coleman:1973ci,Polyakov:1975rr}, $m_{\rm gap}\sim\MKK\,e^{-2\pi/(3g^2)}=\MKK\,e^{-\lambda/9}$. } since they are the Goldstone modes of $SO(5)\to SO(4)$. They form an $O(5)$ sigma model with coupling $g^2=1/(TR_{S^4}^2)=6\pi/\lambda$, where $R_{S^4}=1$ is the radius of the sphere at the tip in our units.


The quadratic fermionic action around the static string at the tip was derived in~\cite{Bigazzi:2022gal} in light-cone $\kappa$-gauge, and in~\cite{Bigazzi:2023oqm} in conformal gauge, from the general quadratic GS action of~\cite{Marolf:2003ye,Martucci:2005rb}. It describes eight two-dimensional Majorana fermions, whose masses are half the mass of the cigar bosons. For the static gauge that we use here, it is obtained from the order-$\Theta^2$ action shown below in~\eqref{eq:L2}, evaluated at the tip. On the physical subspace \eqref{eq:kgauge} this gives
\begin{equation}\label{eq:LF}
\cL_F=-iT\,\Theta\Big(\Gamma^\alpha\partial_\alpha+\tfrac34\Gt\Big)\Theta\,,\quad \Gt \equiv \Gamma^{6789} \,.
\end{equation} 
Since $\Gt$ squares to one and commutes with $\Gamma^\alpha$, the field equation
\begin{equation}
\label{ff} (\Gamma^\alpha\partial_\alpha+m_F\Gt)\Theta=0\,,
\end{equation} 
implies $(\Box-m_F^2)\Theta=0$, with the fermion mass given by
\begin{equation}
m_F=\tfrac34=\tfrac12\MKK\,.
\end{equation}

The free spectrum is summarized in table~\ref{tab:spectrum}. 
Note that, among the single-particle states, the only KK-neutral ones are the phonons.
\begin{table}[t]
\centering\small
\begin{tabular}{lcccll}
\toprule
field & number & mass & KK charge $n$ & $SO(4)$ & origin\\
\midrule
phonons $X^2,X^3$ & 2 & 0 & 0 & singlets & broken translations\\
cigar bosons $y_\pm$ & 2 & $\MKK$ & $\pm1$ & singlets & warp factor\\
$S^4$ modes $z^6,\dots,z^9$ & 4 & 0 & 0 & vector & $SO(5)\to SO(4)$\\
GS fermions $\Theta$ & 8 & $\MKK/2$ & $\pm\frac12$ & $(2,1)\oplus(1,2)$ & RR flux\\
\bottomrule
\end{tabular}
\caption{Fluctuations of the static string at the tip at quadratic order~\cite{Bigazzi:2004ze,Bigazzi:2023oqm}. For each type of mode, we list the number of degrees of freedom, their quantum numbers, and their mass (together with its origin).  The fermions are counted as two-dimensional Majorana fermions; their quantum numbers are detailed in Sec.~\ref{sec:reps}.}
\label{tab:spectrum}
\end{table}

\subsection{The GS action to order \texorpdfstring{$\Theta^4$}{Theta4}}\label{sec:wulff}

We now summarize the construction of Wulff~\cite{Wulff:2013kga} for the expansion of the GS action \eqref{eq:action} to quartic order in the GS spinor $\Theta$.
For this, the superfields $(E_\alpha{}^a,B_{\alpha\beta})$ in~\eqref{eq:action} need to be determined to order $\Theta^4$, which is what \cite{Wulff:2013kga} computed for a general type II background.\footnote{The order-$\Theta^2$ terms were known earlier, see for instance~\cite{Metsaev:1998it} for $AdS_5\times S^5$, \cite{Marolf:2003ye,Martucci:2005rb} for the analogous D-brane actions, and the references in~\cite{Wulff:2013kga}.} In type IIA, the result of \cite{Wulff:2013kga} gives
\begin{gather}
E^a=e^a+\tfrac i2\,\Theta\Gamma^a\cD\Theta+\tfrac i4\,\Theta\Gamma^aE^{(3)}+O(\Theta^6)\,,\label{eq:Ea}\\
B=B^{(0)}+\tfrac i2\,e^c\,\Theta\Gamma_c\Gamma_{11}\cD\Theta-\tfrac18\,\Theta\Gamma^a\cD\Theta\;\Theta\Gamma_a\Gamma_{11}\cD\Theta+\tfrac i4\,e^c\,\Theta\Gamma_c\Gamma_{11}E^{(3)}+O(\Theta^6)\,,\label{eq:B}
\end{gather}
where $e^a$ is the ordinary vielbein, $B^{(0)}$ the ordinary NSNS potential, and products of one-forms are wedge products. The background enters through four operators acting on spinors:
\begin{itemize}
	
\item the RR bispinor 
\begin{equation}
\label{eq:S} \bS= e^\phi\Big(\tfrac12F_{ab}\Gamma^{ab}\Gamma_{11}+\tfrac1{4!}F_{abcd}\Gamma^{abcd}\Big) \, ;
\end{equation}

\item the Killing-spinor operator\footnote{The gravitino supersymmetry variation is $\delta\psi=\cD\epsilon$, with $\epsilon$ a spinor. So Killing spinors obey $\cD\epsilon=0$.}
\begin{equation}
\label{eq:D} \cD=\nabla+\frac18e^aH_{abc}\Gamma^{bc}\Gamma_{11}+\frac18e^a\bS\Gamma_a\,,
\end{equation}
where $\nabla=d+\frac14\omega_{ab}\Gamma^{ab}$, with $\omega_{ab}$ the spin connection;

\item the dilatino operator (the dilatino supersymmetry variation is $\delta\chi=\bT\epsilon$)
\begin{equation}
\label{eq:bT} \bT=\frac i2\nabla_a\phi\,\Gamma^a+\frac i{24}H_{abc}\Gamma^{abc}\Gamma_{11}+\frac i{16}\Gamma_a\bS\Gamma^a \,;
\end{equation}

\item the gravitino field-strength operator $U_{ab}$, which is such that under a SUSY transformation of parameter $\epsilon$, $\delta\psi_{ab}=U_{ab}\epsilon$, with $\psi_{ab}$ the gravitino field-strength. In the background of interest $H=0$, for which $U_{ab}$ reduces to $[\cD_a,\cD_b]$. Its general form at $H\neq 0$ is given in appendix~\ref{app:wulff}.
\end{itemize}
$\bT$ and $U_{ab}$ annihilate Killing spinors. In other words, they measure how far the background is from a supersymmetric one, and both are non-zero here. The cubic term $E^{(3)}$ of the spinor supervielbein \eqref{eq:Ea}, which is written out explicitly in appendix~\ref{app:wulff}, is built from $\cD\Theta$, $\bS$, $\bT$, $U_{ab}$ and three matrices $\sM$, $\tilde\sM$, $\sN$ quadratic in $\Theta$.

Substituting \eqref{eq:Ea}-\eqref{eq:B} into the GS action \eqref{eq:action} and expanding to order $\Theta^4$ yields an expansion of the form
\begin{equation}
\label{SGSexp} S_{\text{GS}} = S_{\text{GS}}^{(0)} + S_{\text{GS}}^{(2)} + S_{\text{GS}}^{(4)} + \cO(\Theta^6) \,,
\end{equation}
where the superscript refers to the order in $\Theta$ of the corresponding term. The order $\Theta^0$ action is the standard bosonic NG + WZ action 
\begin{equation}
\label{SG0} S_{\text{GS}}^{(0)} = -T\int d^2\sigma\Big[\sqrt{-\det g_{\alpha\beta}}-\tfrac12\varepsilon^{\alpha\beta}B^{(0)}_{\alpha\beta}\Big]\,,
\end{equation}
with $g_{\alpha\beta}=e_\alpha\cdot e_\beta$ the induced metric. In the WYM background $H=dB^{(0)}=0$, and we choose the gauge $B^{(0)}=0$, so that $S^{(0)}_{\rm GS}$ is the Nambu--Goto action.

At order $\Theta^2$, the expansion of \eqref{eq:action} gives
\begin{equation}\label{eq:L2}
S_{\text{GS}}^{(2)}=-\frac{iT}{2}\int d^2\sigma\Theta\,\cP^\beta\cD_\beta\Theta\,,\qquad \cP^\beta=\sqrt{-g}\,g^{\alpha\beta}e_\alpha{}^a\Gamma_a-\varepsilon^{\alpha\beta}e_\alpha{}^a\Gamma_a\Gamma_{11}\,,
\end{equation}
where the first term in $\cP^\beta$ comes from the NG term and the second from the WZ term.

To write the order $\Theta^4$ action, it is convenient to introduce the expansion of the supermetric $G_{\alpha\beta}$ in \eqref{eq:action}
\begin{equation}
\label{expG} G_{\alpha\beta}=g_{\alpha\beta}+ G^{(2)}_{\alpha\beta}+ G^{(4)}_{\alpha\beta}+\cO(\Theta^6) \,,
\end{equation} 
where the order $\Theta^2$ and $\Theta^4$ terms are expressed in terms of the expansion of the supervielbein $E_\alpha{}^a$ in \eqref{eq:Ea} as 
\begin{equation}
\label{expG2} G^{(2)}_{\alpha\beta}=e_\alpha\cdot E^{(2)}_\beta+E^{(2)}_\alpha\cdot e_\beta \quad,\quad  G^{(4)}_{\alpha\beta}=e_\alpha\cdot E^{(4)}_\beta+E^{(4)}_\alpha\cdot e_\beta+E^{(2)}_\alpha\cdot E^{(2)}_\beta\,,  
\end{equation}
with $E^{(2)a}\equiv\frac i2\Theta\Gamma^a\cD\Theta$ and $E^{(4)a}\equiv\frac i4\Theta\Gamma^aE^{(3)}$ read from \eqref{eq:Ea}. Expanding the square root in the NG part of the action then gives
\begin{equation}\label{eq:L4}
S_{\text{GS}}^{(4)} = -T\int d^2\sigma\Big\{\tfrac12\sqrt{-g}\,g^{\alpha\beta} G^{(4)}_{\alpha\beta}+\sqrt{-g}\Big[\tfrac18\big(g^{\alpha\beta} G^{(2)}_{\alpha\beta}\big)^2-\tfrac14g^{\alpha\gamma}g^{\beta\delta} G^{(2)}_{\alpha\beta} G^{(2)}_{\gamma\delta}\Big]-\tfrac12\varepsilon^{\alpha\beta}B^{(4)}_{\alpha\beta}\Big\},
\end{equation}
with the order-$\Theta^4$ two-form superfield $B^{(4)}$ read from \eqref{eq:B}. Substituting \eqref{eq:Ea}-\eqref{eq:B} and \eqref{expG2} into \eqref{eq:L4} finally gives the following expression for the GS action at order $\Theta^4$
\begin{align}
S_{\text{GS}}^{(4)} ={}& -T\int d^2\sigma\,\sqrt{-g}\,\Big[\tfrac i4\,\Theta\Gamma^\alpha E^{(3)}_\alpha-\tfrac18\,\big(\Theta\Gamma^a\cD^\alpha\Theta\big)\big(\Theta\Gamma_a\cD_\alpha\Theta\big)-\tfrac18\big(\Theta\Gamma^\alpha\cD_\alpha\Theta\big)^2\nn\\
&\hspace{3.3cm}+\tfrac18\big(\Theta\Gamma^\alpha\cD^\beta\Theta\big)\big(\Theta\Gamma_\alpha\cD_\beta\Theta\big)+\tfrac18\big(\Theta\Gamma^\alpha\cD^\beta\Theta\big)\big(\Theta\Gamma_\beta\cD_\alpha\Theta\big)\Big]\nn\\
&-T\int d^2\sigma\,\varepsilon^{\alpha\beta}\Big[\tfrac18\big(\Theta\Gamma^a\cD_\alpha\Theta\big)\big(\Theta\Gamma_a\Gamma_{11}\cD_\beta\Theta\big)-\tfrac i4\,\Theta\Gamma_\alpha\Gamma_{11}E^{(3)}_\beta\Big]\,,\label{eq:S4final}
\end{align}
where $\Gamma_\alpha\equiv e_\alpha{}^a\Gamma_a$ are the pulled-back gamma matrices, worldsheet indices are raised with $g^{\alpha\beta}$, and
\begin{equation}
\label{DaTh} \cD_\alpha\Theta=\partial_\alpha\Theta+\frac14\omega_{\alpha ab}\Gamma^{ab}\Theta+\frac18\bS\Gamma_\alpha\Theta\,,
\end{equation} 
is the pull-back of~\eqref{eq:D} for $H=0$, with $\omega_{\alpha ab}=\partial_\alpha X^m\omega_{m ab}$.  The operators $\bS$, $\cD$, $\bT$ and $U_{ab}$ are defined below equation~\eqref{eq:B}, and $E^{(3)}$ is given in~\eqref{eq:E3}.

These expressions simplify when substituting the WYM background \eqref{eq:witten-metric}-\eqref{eq:witten-fields}, which in particular has $F_2 = H = 0$. Also, at the tip of geometry where the GS action is evaluated, the following identities hold 
\begin{equation}
\label{idtip} \nabla\phi=\nabla\bS=0 \quad,\quad e^\phi F_{6789} = 3 \,.
\end{equation}
Moreover, up to first non-trivial order in the transverse coordinates $y^p$ ($p=4,5$) and $z^I$ ($I=6,\dots,9$), the vielbein near the tip can be read from~\eqref{eq:warped},
\begin{gather}
e^\mu=A(\rho)\,dx^\mu\,,\qquad e^p=dy^p-\tfrac K6\big(\rho^2\delta_{pq}-y^py^q\big)dy^q+\dots\,,\nn\\
e^I=D(\rho)\Big[dz^I-\tfrac16\big(z^2\delta_{IJ}-z^Iz^J\big)dz^J+\dots\Big]\,,\label{eq:vielbein-tip}
\end{gather}
with $K=\frac32$, $A=1+\frac9{16}\rho^2+\dots$ and $D=1+\frac3{16}\rho^2+\dots$. Solving $de^a+\omega^a{}_b\wedge e^b=0$ then gives the non-vanishing components of the spin connection,
\begin{gather}
\omega_{\mu p}=\tfrac98\,\eta_{\mu\nu}\,y^p\,dx^\nu\,,\qquad \omega_{45}=\tfrac34\big(y^4dy^5-y^5dy^4\big)\,,\nn\\
\omega_{Ip}=\tfrac38\,y^p\,dz^I\,,\qquad \omega_{IJ}=\tfrac12\big(z^Idz^J-z^Jdz^I\big)\,,\label{eq:omega-tip}
\end{gather}
up to terms of second order in $(y,z)$. At the tip, $y=z=0$, the vielbein is therefore $e_m{}^a=\delta_m^a$ and the spin connection vanishes. Using these results, we find that the operators $\bS$, $\cD$, $\bT$ and $U_{ab}$ reduce to
\begin{equation}\nn
\bS=3\Gt\,,\qquad \cD = d + \frac{3}{8}e^a\Gt\Gamma_a \,,\qquad \bT=\tfrac{i}{16}\Gamma_a\bS\Gamma^a=\tfrac{3i}8\,\Gt\,, 
\end{equation}
\begin{equation}
\label{eq:STU} U_{ab}=\tfrac14R_{abcd}\Gamma^{cd}+\tfrac1{64}\big[\bS\Gamma_a,\bS\Gamma_b\big]\,,
\end{equation}
with $\Gt = \Gamma^{6789}$. The components of $U_{ab}$ are computed explicitly in appendix~\ref{app:wulff}, where it is shown that each of them is a multiple of $\Gamma_{ab}$.

\section{The worldsheet axion as a bound state of worldsheet fermions}\label{sec:axion}

In this section, we investigate the existence of bound states for the fermions on the worldsheet of the GS string at the tip of the WYM geometry. This is based on the worldsheet action presented in the previous section. In particular, we will see that the main tree level fermion-fermion interaction comes from the order $\Theta^4$ part of the action.

\subsection{Two-fermion states}\label{sec:reps}

The first step to analyze the formation of fermion bound states, is to understand what are the two-fermion states that can exist on the worldsheet. For this, we first classify the eight one-particle fermionic states into eigenstates of the various conserved charges listed in section \ref{sec:symmetries}. Representation theory then determines what are the allowed quantum numbers for the two-fermion states. 

Plane waves at rest,
\begin{equation}
\label{Threst} \Theta=u\,e^{-iEt}\,,
\end{equation}
solve the free equation \eqref{ff} with $E=\pm m_F$. On the physical subspace \eqref{eq:kgauge} there are eight positive-frequency solutions $u_A$, $A=1,\dots,8$, whose explicit form is given in appendix~\ref{app:twoparticle}. They can be chosen as simultaneous eigenvectors of the commuting operators $J=\frac i2\Gamma^{23}$, $n=\frac i2\Gamma^{45}$, the Cartan generators $\frac i2\Gamma^{67}$, $\frac i2\Gamma^{89}$ of $SO(4) = SU(2)\times SU(2)$, and the $SO(4)$ chirality $\Gt=\Gamma^{6789}$. They form four $SU(2)$ doublets that we label as:
\begin{equation}\label{eq:species}
\begin{array}{c|ccc}
\text{species} & \Gt & (J,n) & SU(2)\times SU(2)\\\hline
a & +1 & (+\frac12,+\frac12) & (2,1)\\
\bar a & +1 & (-\frac12,-\frac12) & (2,1)\\
b & -1 & (+\frac12,-\frac12) & (1,2)\\
\bar b & -1 & (-\frac12,+\frac12) & (1,2)
\end{array}
\end{equation}
where $\bar a$ is the antiparticle of $a$, and $\bar b$ that of $b$. In the following, we denote by $N_b$ the number of fermions of type $b$ or $\bar b$, i.e.\ with $\Gt=-1$. Note that, since $\Theta$ is real, the negative-frequency solutions are the complex conjugates $\bar u_A$.

Since worldsheet interactions are controlled by the small parameter $x$ in~\eqref{defx}, any bound state that we find will be weakly bound. In this regime, we may focus on two-fermion states with small relative momentum (and zero total momentum), for which it is appropriate to use a non-relativistic ansatz of the form
\begin{equation}\label{eq:twobody}
|\chi,\Psi\rangle=\sum_{A,B}\chi_{AB}\int d\sigma_1d\sigma_2\,\Psi(\sigma_1-\sigma_2)\,\psi_A^\dagger(\sigma_1)\psi_B^\dagger(\sigma_2)|0\rangle\,,
\end{equation}
where $\psi_A^\dagger(\sigma)$ creates a fermion of type $A$ (among the eight species in~\eqref{eq:species}) at position $\sigma$ along the string, $\chi_{AB}$ is the internal wavefunction and $\Psi$ the relative wavefunction. Fermi statistics keeps only the part of $\chi\otimes\Psi$ that is odd under $(A\leftrightarrow B,\ \sigma\to-\sigma)$. An even relative wavefunction (s-wave) therefore comes with an antisymmetric $\chi$, which gives 28 internal states, and an odd one (p-wave) with a symmetric $\chi$, which gives 36. In the following, we focus on the 28 s-wave states (which can form bound states; see below), which decompose under $(J,n,SO(4),N_b)$ as shown in table~\ref{tab:channels} (see appendix~\ref{app:twoparticle} for details).

To focus on the sector of the theory which couples to the phonons, we wish to select only KK-neutral states. States with $J=0$ and $n=0$ are $a\bar a$ and $b\bar b$ pairs, and each contains one $SO(4)$ singlet, $(a\bar a)_1$ and $(b\bar b)_1$. Since $a\neq\bar a$, each singlet exists both with an antisymmetric and with a symmetric $\chi$. There are therefore four KK-neutral, $J=0$ two-fermion states: two s-waves and two p-waves. Their parities, obtained from the action of the operators of table~\ref{tab:discrete} on the spinors $u_A$ (see appendix~\ref{app:twoparticle}), are
\begin{equation}\label{eq:parities}
\text{s-wave:}\quad (P_\perp,P_\parallel)=(-,-)\,,\qquad\qquad \text{p-wave:}\quad (P_\perp,P_\parallel)=(+,+)\,.
\end{equation}
These signs can be understood simply. $P_\perp$ flips $J$ and $n$, so it exchanges $a$ and $\bar a$. The antisymmetric and the symmetric singlets therefore have opposite $P_\perp$. $P_\parallel$ acts with $-1$ on $a\bar a$ and $b\bar b$ pairs (see appendix~\ref{app:twoparticle}), and also reverses worldsheet positions. In total, it therefore contributes $+1$ for an s-wave and $-1$ for a p-wave. 

Finally, the reflection $R$ anticommutes with $\Gt$ and exchanges $a\bar a$ with $b\bar b$. Its eigenstates are
\begin{equation}\label{eq:Rstates}
B=\tfrac{1}{\sqrt2}\big[(a\bar a)_1+(b\bar b)_1\big]\,,\qquad B'=\tfrac{1}{\sqrt2}\big[(a\bar a)_1-(b\bar b)_1\big]\,,
\end{equation}
with $R=+1$ and $R=-1$ respectively. We use the same letters for the bound states found below.

Now two conditions select a unique candidate for a fermion bound state that couples to phonons. First, the interaction between two fermions is a contact term (see section~\ref{sec:cubic}). It is felt only by even relative wavefunctions, so at weak coupling only s-waves can bind. Second, the phonons are $R$-even, so only the $R$-even state can couple to a phonon pair. The only KK-neutral two-fermion state that can bind and couple to the phonons is therefore the s-wave $B$, which is a pseudoscalar ($0^{--}$), exactly like the worldsheet axion.

\subsection{Binding energy}\label{sec:binding}

To compute the binding energy for the worldsheet axion, we will now expand the GS fermion $\Theta$ into the one particle states of the previous section. Near threshold  (i.e. for relative momenta $p\ll m_F$), we expand the GS spinor in non-relativistic fields
\begin{equation}\label{eq:nr}
\Theta(t,\sigma)=\sum_{A=1}^8\big(u_A\,\psi_A(t,\sigma)+\bar u_A\,\psib_A(t,\sigma)\big)\,,\qquad \bar u_B^T\big(K^0+K^{0T}\big)u_A=i\,\delta_{AB}\,,
\end{equation}
where the $u_A$'s are the independent zero-momentum polarizations introduced in the previous section, $\psi_A(t,\sigma)$ are Grassmann fields and the kinetic operator $K^0=-\frac{iT}{2}C\cP^0$ is the matrix multiplying $\partial_t\Theta$ in the order $\Theta^2$ worldsheet action \eqref{eq:L2}. After quantisation $\psi_A$ annihilates a fermion of type $A$ at position $\sigma$, and $\psib_A\mapsto\psi_A^\dagger$ creates it. With this normalisation the free Lagrangian \eqref{eq:LF} is canonical for the non-relativistic fields $\psi_A$ (see appendix~\ref{app:twoparticle}),
\begin{equation}\label{eq:L0nr}
\cL_F=\sum_A\psib_A\Big(i\partial_t-m_F+\frac{\partial_\sigma^2}{2m_F}\Big)\psi_A\,.
\end{equation}
This implies in particular that after quantization, the creation and annihilation operators obey canonical anti-commutation relations, $\{\psi_A(\sigma_1),\psi_B^\dagger(\sigma_2)\} = \delta_{AB}\delta(\sigma_1-\sigma_2)$. 

Relativistic corrections to the kinetic energy in \eqref{eq:L0nr} are suppressed by $(p/m_F)^2$, where $p$ is the relative momentum. In a bound state, $p$ is proportional to the inverse size $\kappa$, which we find below to be of order $x\,m_F$. Relativistic corrections are therefore of order $\cO(x^2)$, where $x=\MKK^2/\sigma_s$ is the dimensionless coupling defined in~\eqref{defx}.

The interactions of the worldsheet fermions at threshold can now be read by substituting the expansion \eqref{eq:nr} into the non-linear part of the GS action \eqref{eq:action}. At tree-level, two types of vertices may contribute:
\begin{itemize}
	\item Cubic vertices with a bosonic mode $\Theta\Theta \varphi$, which generate boson exchange interactions;
	\item Quartic vertices $\Theta\Theta\Theta\Theta$, which generate contact interactions.
\end{itemize} 
We will first show that the cubic vertices vanish identically, before computing the quartic vertices for each channel mentioned in the previous subsection (with final result in table~\ref{tab:channels}). In particular, the pseudoscalar vertex directly determines the axion binding energy.

\subsubsection{Cubic vertices vanish}
\label{sec:cubic}

The bosonic worldsheet fields correspond to the transverse target space coordinates $X^{2,3}$, $y^{4,5}$ and $z^{6,7,8,9}$ (see table~\ref{tab:coords}). In each cubic term of the form $\varphi\Theta^2$, the transverse index of the boson must contract with exactly one transverse gamma matrix. The fermion bilinear that couples to $\varphi$ therefore has the form $\Theta_1 \Pi\Theta_2$, with $\Pi$ a product containing an odd number\footnote{The matrix in each bilinear is built from gamma matrices, worldsheet derivatives and background tensors at the tip, $\eta_{ab}$, $\epsilon_{23}$, $\epsilon_{45}$, $F_{6789}$, $R_{abcd}$, all of which carry an even number of transverse indices. Since the boson carries one, an odd number of transverse indices must be contracted with gamma matrices.} of the transverse matrices $\Gamma_2,\dots,\Gamma_9$. Such a product $\Pi$ anticommutes with $\Gk=\Gamma^{2\cdots9}$. Since $C$ commutes with $\Gk$ and $\Gk$ is symmetric, $\Theta_1^TCX\Theta_2$ pairs the eigenspace $\Gk=-1$ only with the eigenspace $\Gk=+1$, and therefore vanishes on physical spinors.

This is the selection rule of boson parity (table~\ref{tab:discrete}). The rotation by $\pi$ in the four transverse planes flips all eight transverse bosons and acts on spinors as $\Gamma^{23}\Gamma^{45}\Gamma^{67}\Gamma^{89}=\Gk$, i.e.\ as $-1$ on physical fermions. Since the action is even in $\Theta$, every term with an odd number of bosonic fluctuations vanishes in the $\kappa$-fixed theory at the tip. Consequently all $s$-, $t$- and $u$-channel boson exchanges between fermions vanish.

\subsubsection{Contact interaction}

We will now discuss the quartic contact interactions between the worldsheet fermions. At leading order in the interaction strength $x$, the corresponding vertices can be computed by evaluating the order $\Theta^4$ GS action \eqref{eq:S4final} on free fermions at rest, \eqref{eq:nr}. Then $\partial_\sigma\Theta=0$ and, by the free field equation, $\partial_t\Theta=m_F\Gamma^0\Gt\,\Theta$. With $\Gamma_0=-\Gamma^0$ and $m_F=\frac34$, the Killing-spinor derivatives \eqref{eq:D} become
\begin{equation}\label{eq:Dthreshold}
	\cD_t\Theta=\tfrac38\,\Gamma^0\Gt\,\Theta\,,\qquad \cD_\sigma\Theta=\tfrac38\,\Gamma^1\Gt\,\Theta\,,
\end{equation}
so that every quartic term reduces to a quartic form in $\Theta$ with constant matrices. The full set is listed in appendix~\ref{app:contact}.

Substituting the ansatz~\eqref{eq:nr} finally generates a set of Grassmann monomials of the form $\psib\psib\psi\psi$,\footnote{The monomials that do not conserve the number of fermions, $\psi\psi\psi\psi$, $\psi\psi\psi\psib$ and their conjugates, do not contribute at leading order in the non-relativistic limit. They correct the contact coupling $v$ by terms of order $x^2$.} with $\psi$ the non-relativistic fields of~\eqref{eq:nr}. From the resulting expression, the non-relativistic interaction Hamiltonian\footnote{Without forgetting the minus sign to go from the Lagrangian to the Hamiltonian.} is finally obtained by mapping each Grassmann monomial to normal ordered Fock space operator\footnote{Other operator orderings differ from~\eqref{eq:fock} by one-body terms $\psi^\dagger\psi$ and constants. These terms are proportional to $\delta(0)$, i.e.\ ultraviolet divergent. They correspond to tadpole contributions to the fermion self-energy, which renormalise $m_F$ and the vacuum energy at order $x$, and shift the threshold and the bound states by the same amount. The binding is independent of the ordering.} as 
\begin{equation}\label{eq:fock}
\psi_A\psi_B\psib_C\psib_D\ \longmapsto\ \psi_C^\dagger\psi_D^\dagger\psi_A\psi_B\,,
\end{equation}
which gives an expression of the form
\begin{equation}\label{eq:Hint}
H_{\rm int}=\frac12\sum_{A,B,C,D}\int d\sigma\;\mathcal W_{CD,AB}\,\psi_C^\dagger(\sigma)\psi_D^\dagger(\sigma)\psi_B(\sigma)\psi_A(\sigma)\,,
\end{equation}
with $\mathcal W_{CD,AB}$ antisymmetric in $(A,B)$ and in $(C,D)$. Using that
\begin{equation}
\label{intres1} \psi_B(\sigma)\psi_A(\sigma)\psi_E^\dagger(\sigma_1)\psi_F^\dagger(\sigma_2)|0\rangle=(\delta_{AE}\delta_{BF}-\delta_{AF}\delta_{BE})\,\delta(\sigma-\sigma_1)\delta(\sigma-\sigma_2)|0\rangle\,,
\end{equation}
the action of \eqref{eq:Hint} on the two-particle states~\eqref{eq:twobody} reads:
\begin{equation}\nn
H_{\rm int}\,|\chi,\Psi\rangle=|W\chi,\,\delta\,\Psi\rangle\,,
\end{equation}
\begin{equation}\label{eq:Hint-2body}
(W\chi)_{CD}\equiv\sum_{A,B}\mathcal W_{CD,AB}\,\chi_{AB}\,,\qquad (\delta\,\Psi)(\sigma) \equiv \delta(\sigma)\Psi(\sigma) \,.
\end{equation}
On the two-fermion sector, there is therefore a contact interaction $W\,\delta(\sigma_1-\sigma_2)$, where $W$ is a Hermitian $28\times28$ matrix acting on the antisymmetric internal states, whereas the interaction vanishes for symmetric internal states (p-wave), whose odd wavefunction vanishes at $\sigma=0$.

Table~\ref{tab:channels} shows the eigenvalues of $W$ in all two-fermion channels, which are derived in appendix~\ref{app:contact}. 
\begin{table}[h]
	\centering\small
	\begin{tabular}{lcccccr}
		\toprule
		pair & $J$ & $n$ & $SO(4)$ & $N_b$ & states & $v/x$\\
		\midrule
		$(a\bar a)_1$, $(b\bar b)_1$ & $0$ & $0$ & $(1,1)$ & $0$, $2$ & $1+1$ & $-5/6$\\
		$(a\bar a)_3$, $(b\bar b)_3$ & $0$ & $0$ & $(3,1)$, $(1,3)$ & $0$, $2$ & $3+3$ & $+1/18$\\
		$ab$, $\bar a\bar b$ & $\pm1$ & $0$ & $(2,2)$ & $1$ & $4+4$ & $-1/6$\\
		$aa$, $\bar a\bar a$ & $\pm1$ & $\pm1$ & $(1,1)$ & $0$ & $1+1$ & $0$\\
		$bb$, $\bar b\bar b$ & $\pm1$ & $\mp1$ & $(1,1)$ & $2$ & $1+1$ & $0$\\
		$a\bar b$, $\bar ab$ & $0$ & $\pm1$ & $(2,2)$ & $1$ & $4+4$ & $0$\\
		\bottomrule
	\end{tabular}
	\caption{Threshold contact interaction $v$ between two fermions at rest, in s-wave, in units of $x=\MKK^2/\sigma_s$. The interaction vanishes in all KK-charged channels ($n\neq0$). The first line contains the axion $B$ and its partner $B'$, equation~\eqref{eq:Rstates}.}
	\label{tab:channels}
\end{table}
Three features stand out. First, the interaction vanishes identically in all KK-charged channels. Second, the most attractive channel is the KK-neutral, pseudoscalar one denoted $B$ above, with
\begin{equation}\label{eq:vB}
	v_B=-\frac56\,x\,.
\end{equation}
It therefore contains a bound state: the axion (in one dimension any attraction binds; see appendix~\ref{app:boundstates}). Third, both members of the doublet~\eqref{eq:Rstates} have the same binding energy. This arises because the matrix $W$ turns out to be symmetric not only under $R$, but also under $N_b$.

Given the interaction vertex \eqref{eq:vB}, the axion wavefunction at threshold may be computed by solving the appropriate Schr\"odinger equation. The free part of the Hamiltonian follows from~\eqref{eq:L0nr},
\begin{equation}\label{eq:H0nr}
H_0=\sum_A\int d\sigma\;\psi_A^\dagger(\sigma)\Big(m_F-\frac{\partial_\sigma^2}{2m_F}\Big)\psi_A(\sigma)\,,
\end{equation}
which acts on the two particles state \eqref{eq:twobody} as
\begin{equation}
\label{eq:H0Psi} H_0|\chi,\Psi\rangle=\Big|\chi,\Big(2m_F-\frac{\partial_{\sigma_1}^2+\partial_{\sigma_2}^2}{2m_F}\Big)\Psi\Big\rangle\,,
\end{equation}
where the derivatives act on $\Psi(\sigma_1-\sigma_2)$. In terms of the relative coordinate $\sigma=\sigma_1-\sigma_2$, $\partial_{\sigma_1}^2+\partial_{\sigma_2}^2=2\partial_\sigma^2$ on functions of $\sigma$ alone, i.e.\ at zero total momentum. Combining with the interacting Hamiltonian~\eqref{eq:Hint-2body}, for $\chi$ an eigenvector of $W$ with eigenvalue $v$, the Schr\"odinger equation $H|\chi,\Psi\rangle=E|\chi,\Psi\rangle$ reduces to $H_{\rm rel}\Psi=(E-2m_F)\Psi$, with the relative Hamiltonian given by
\begin{equation}\label{eq:Hrel}
H_{\rm rel}=-\frac{1}{m_F}\,\partial_\sigma^2+v\,\delta(\sigma)\,.
\end{equation}
For a bound state of energy $E=2m_F-E_B$, the wave function $\Psi$ then obeys
\begin{equation}
\label{eq:SE} -\frac{1}{m_F}\,\partial_\sigma^2\Psi+v\,\delta(\sigma)\Psi = - E_B\Psi \, .
\end{equation}
If $v<0$, this equation has a normalisable even solution
\begin{equation}
\label{solSE} \Psi=\sqrt\kappa\,e^{-\kappa|\sigma|}\,.
\end{equation}
In particular, integrating \eqref{eq:SE} infinitesimally close to $\sigma=0$ gives the following jump condition
\begin{equation} \label{eq:jump} -\frac1{m_F}[\Psi'(0^+)-\Psi'(0^-)]+v\Psi(0)=0 \, .
\end{equation} 
Equations \eqref{eq:SE} and \eqref{eq:jump} together imply that the bound state size and binding energy are given by
\begin{equation}\label{eq:EB-general}
\kappa=\frac{m_F|v|}{2}\,,\qquad E_B=\frac{\kappa^2}{m_F}=\frac{m_Fv^2}{4}\,.
\end{equation}

It is a good place to remind the reader that the $\delta$-potential, from which \eqref{eq:EB-general} was derived, neglects the dependence of the vertex on the relative momentum and the relativistic corrections to the kinetic energy. The momentum dependence of the vertex comes from the dependence of the polarisations $u_A(p)$ and from the derivative couplings in~\eqref{eq:S4final}, which vanish at rest. All these corrections are controlled by $\kappa/m_F = \cO(x)$, which is also the order of loop corrections.

Finally, substituting the expression \eqref{eq:sigma} for $x$ in terms of the model parameters gives
\begin{gather}
	E_B=\frac{25}{288}\,\MKK\,x^2=\frac{18225\,\pi^2}{1152\,\lambda^2}\,\MKK\simeq\frac{156}{\lambda^2}\,\MKK\,,\nn\\
	M_B=\MKK-E_B\,,\qquad \frac{\kappa}{m_F}=\frac{5}{12}\,x\simeq\frac{17.7}{\lambda}\,.\label{eq:EB}
\end{gather}
The weak-interaction expansion is thus seen to be controlled for $\lambda\gg18$. At leading order the axion mass is $m_a=M_B\simeq\MKK$, so that $m_a\ls=\MKK/\sqrt{\sigma_s}=\sqrt x$. Matching the lattice value $m_a\ls\simeq1.85$~\cite{Dubovsky:2014fma} therefore requires $x\simeq3.4$, i.e.\ $\lambda=27\pi/(2x)\simeq12$, well outside the controlled regime. There $\kappa/m_F\simeq1.4$, and the leading-order binding energy~\eqref{eq:EB} is $E_B\simeq\MKK$. The comparison with the lattice in section~\ref{sec:Q} is therefore only qualitative.

\subsection{Coupling to the phonons}\label{sec:Q}

Now that we have established the existence of an axionic bound state on the worldsheet of the WYM torelon, we wish to verify that its coupling to the phonons matches the expectation from effective theory, and identify the corresponding coupling constant. 

As a reminder, effective theory predicts that the worldsheet axion $a$ couples to phonon pairs through the self-intersection density of the worldsheet~\cite{Polyakov:1986cs,Dubovsky:2013gi,Dubovsky:2015zey,Gaikwad:2023hof}:
\begin{equation}\label{eq:La}
	\cL_a=-\tfrac12(\partial a)^2-\tfrac12m_a^2a^2-\ls^2Q\,a\,\epsilon_{ij}\epsilon^{\alpha\beta}\partial_\alpha\partial_\gamma X^i\,\partial_\beta\partial^\gamma X^j\,,
\end{equation}
In the notation of~\cite{Dubovsky:2014fma}, $Q=\alpha/8\pi$, defined for canonically normalized phonons. For the decay at rest $a\to X^2(k_1)X^3(k_2)$ (with $k_{1,2}=\frac{1}{2}m_a(1,\pm1)$), this gives the amplitude
\begin{equation}
\label{eq:Aa}
	|\cA(a\to X^2X^3)|=\tfrac12\,\ls^2Q\,m_a^4\,.
\end{equation}
From this result, the decay rate is obtained via Fermi's golden rule, by computing the appropriate two-body phase space, as detailed in appendix~\ref{app:amplitude}. This gives 
\begin{equation}
\label{eq:Ga} \Gamma_a=\frac{|\cA|^2}{2m_a^3}=\frac{Q^2m_a^5\ls^4}{8} \, .
\end{equation}

For comparison with \eqref{eq:La}, we now wish to identify, in our setting, how the axion bound state $B$ couples to a pair of phonons. At tree level there are a priori two contributions to the corresponding decay process: a contact term from the $\cO(X^2)$ part of the order $\Theta^2$ worldsheet action~\eqref{eq:L2}, and fermion exchange between two $\cO(X)$ vertices. As discussed in section~\ref{sec:cubic}, the $O(X)$ vertex vanishes on physical spinors, so only the contact term contributes. 

To identify the contact interaction, we need to evaluate the order-$\Theta^2$ Lagrangian~\eqref{eq:L2} in a phonon background, up to quadratic order in the phonon field $X$. In fact, since the directions $x^{2,3}$ are flat and the background does not depend on them, \eqref{eq:L2} is exact at finite $X$. The associated Lagrangian is
\begin{gather}
	\cL_2[X]=-\frac{iT}{2}\,\Theta\,\cP^\beta\Big(\partial_\beta+\tfrac18\bS\,\Gf_\beta\Big)\Theta\,,\nn\\
	\Gf_\alpha=\Gamma_\alpha+\partial_\alpha X^i\Gamma_i\,,\qquad
	\cP^\beta=\sqrt{-g}\,g^{\alpha\beta}\Gf_\alpha-\varepsilon^{\alpha\beta}\Gf_\alpha\Gamma_{11}\,,\label{eq:LFX}
\end{gather}
with $g_{\alpha\beta}=\eta_{\alpha\beta}+\partial_\alpha X^i\partial_\beta X^i$. Here $X^i$ are the dimensionful phonons, related to the canonically normalized ones as $X^i_{\rm can}=\sqrt T X^i$. The $\Gf_\alpha$ are the pulled-back gamma matrices.

For the final state $X^2X^3$, only the flux term $\frac18\bS\,\Gf\otimes\Gf$ contributes, because the metric terms require equal polarisations. The corresponding terms are 
\begin{equation}
\label{eq:L2S}	\cL_{2,S}[X] = -\frac{iT}{16}\;\Theta\big(\eta^{\alpha\beta}\partial_\alpha X^i\Gamma_i-\varepsilon^{\alpha\beta}\partial_\alpha X^i\Gamma_i\Gamma_{11}\big)\bS\,\Gamma_j\,\partial_\beta X^j\,\Theta\,.
\end{equation}
For distinct phonon polarizations, $i\neq j$, $\Gamma_i\Gamma_j=\epsilon_{ij}\Gamma_{23}$ involves the generator of rotations about the string axis, which makes the coupling pseudoscalar. The $\eta^{\alpha\beta}$ term in \eqref{eq:L2S} then drops out from the pseudoscalar coupling, since it is symmetric in $(i,j)$. Using $\Gamma_{11}\Gt\Gamma_{23}=-\Gamma^{0145}$ in \eqref{eq:L2S}, the expression for the axion-phonon contact interaction is finally found to take the form  
\begin{equation}\label{eq:jacobian}
	\cL_{BX^2}=\frac{3i}{8}\,T\,\mathcal{B}\,\det\big(\partial_\alpha X^i\big)\,,\qquad \mathcal{B}\equiv\Theta\Gamma^{0145}\Theta\,.
\end{equation}

For on-shell particles, equation \eqref{eq:jacobian} reduces to the self-intersection form \eqref{eq:La}, as we now explain. First, on-shell phonons obey $\Box X^i=0$, for which
\begin{equation}
\Box\det\big(\partial_\alpha X^i\big)=\epsilon_{ij}\epsilon^{\alpha\beta}\partial_\alpha\partial_\gamma X^i\,\partial_\beta\partial^\gamma X^j\,.
\end{equation}
Moreover, on the bound-state mass shell, the fermion bi-linear $\mathcal{B}$ in \eqref{eq:jacobian} obeys $\Box\mathcal{B}=M_B^2\,\mathcal{B}$. Integrating by parts twice, the coupling~\eqref{eq:jacobian} is therefore equivalent on shell to
\begin{equation}
\label{eq:L2si} \cL_{BX^2,\text{si}} = \frac{3i}{8}\frac{T}{M_B^2}\,\mathcal{B}\,\epsilon_{ij}\epsilon^{\alpha\beta}\partial_\alpha\partial_\gamma X^i\partial_\beta\partial^\gamma X^j\,.
\end{equation}
Projecting $\mathcal{B}$ onto the bound state reproduces exactly the axion coupling~\eqref{eq:La}, with coupling constant $Q$ identified as
\begin{equation}\label{eq:Qformula}
Q=\frac{3}{8\,\ls^2M_B^2}\,\big|\langle0|\mathcal B|B\rangle\big|\,.
\end{equation}

To compute the axion-phonon coupling, the last ingredient that we need is therefore the overlap of the fermion bi-linear operator $\mathcal{B}$ in~\eqref{eq:jacobian} with the axion bound state $B$. Since $\mathcal B$ is a local operator, which in terms of the non-relativistic fields~\eqref{eq:nr} is a sum of products $\psi_A(\sigma)\psi_B(\sigma)$ at the same point, its action on a two-fermion state~\eqref{eq:twobody} involves only the relative wavefunction $\Psi(\sigma)$ at zero separation. Its matrix element~\eqref{eq:Qformula} with the bound state can therefore be written as
\begin{equation}\label{eq:OB}
\langle0|\mathcal{B}|B\rangle=\sqrt{2M_B}\;\Psi(0)\;\langle0|\mathcal{B}|\alpha_B\rangle\,,\qquad |\Psi(0)|^2=\kappa\,,
\end{equation}
where $\Psi(\sigma)$ is the bound-state relative wavefunction \eqref{solSE}, and $\langle0|\mathcal{B}|\alpha_B\rangle$ is the matrix element for a pair in the internal state $\alpha_B$ at zero separation (defined in \eqref{abbp}), computed with the non-relativistic normalisation~\eqref{eq:nr}. The factor $\sqrt{2M_B}$ converts to the relativistic normalisation of the axion field $a$ in \eqref{eq:Aa}-\eqref{eq:Ga} (see appendix \ref{app:amplitude} for details). 
With the explicit spinors $u_A$ one finds (see appendix~\ref{app:twoparticle})
\begin{equation}
\label{melt} |\langle0|\mathcal{B}|\alpha_B\rangle|=\frac{4\MKK}{3\sigma_s}\,.
\end{equation}
Finally inserting the values of $\kappa$ and $M_B$ from~\eqref{eq:EB}, equations~\eqref{eq:Qformula} and~\eqref{eq:OB} imply that the axion-phonon coupling at leading order in $\lambda^{-1}$ is given by
\begin{equation}\label{eq:Q}
Q=\frac{\sqrt{15}}{12}\,\frac{M_B}{\sqrt{\sigma_s}}=\sqrt{\frac{45\pi}{32\lambda}}\simeq\frac{2.1}{\sqrt\lambda}\,,
\end{equation}
and the width~\eqref{eq:Ga} is
\begin{equation}
\label{eq:GB} \frac{\Gamma_B}{E_B}=\frac{3}{20}\,x\,.
\end{equation}
Since $\Gamma_B\ll E_B$ for $x\ll1$, the axion is a narrow resonance in the controlled regime.

\paragraph{Comparison with the lattice.}
An interesting quantity to compare with the lattice is the ratio 
\begin{equation}\label{eq:Qratio}
\frac{Q}{m_a\ls}=\frac{\sqrt{15}}{12}\simeq0.32\,,
\end{equation}
which is $\lambda$-independent at leading order in $\lambda^{-1}$. It is therefore a parameter-independent prediction of the holographic model in the regime under control. This is to be compared with $0.20$ from the $SU(3)$ data of~\cite{Athenodorou:2024loq} ($m_a\ls=1.812$, $Q=0.365$). Table~\ref{tab:axion} collects the numbers. The holographic ratio is within a factor $1.6$ of the lattice value, with no free parameter.
\begin{table}[t]
\centering\small
\begin{tabular}{lcc}
\toprule
 & lattice $SU(3)$ & WYM, leading order\\
\midrule
$m_a\ls$ &  $1.81$ & $\sqrt x=(27\pi/2\lambda)^{1/2}\simeq6.5/\sqrt\lambda$\\
$Q$ & $0.365$ & $\frac{\sqrt{15}}{12}\sqrt x\simeq2.1/\sqrt\lambda$\\
$Q/(m_a\ls)$ & $0.20$ & $\sqrt{15}/12\simeq0.32$\\
$\Gamma_a/m_a$ & $0.21$ & $\frac{5}{384}\,x^3$\\
\bottomrule
\end{tabular}
\caption{The worldsheet axion: lattice fits~\cite{Athenodorou:2024loq} and the holographic leading-order result.}
\label{tab:axion}
\end{table}

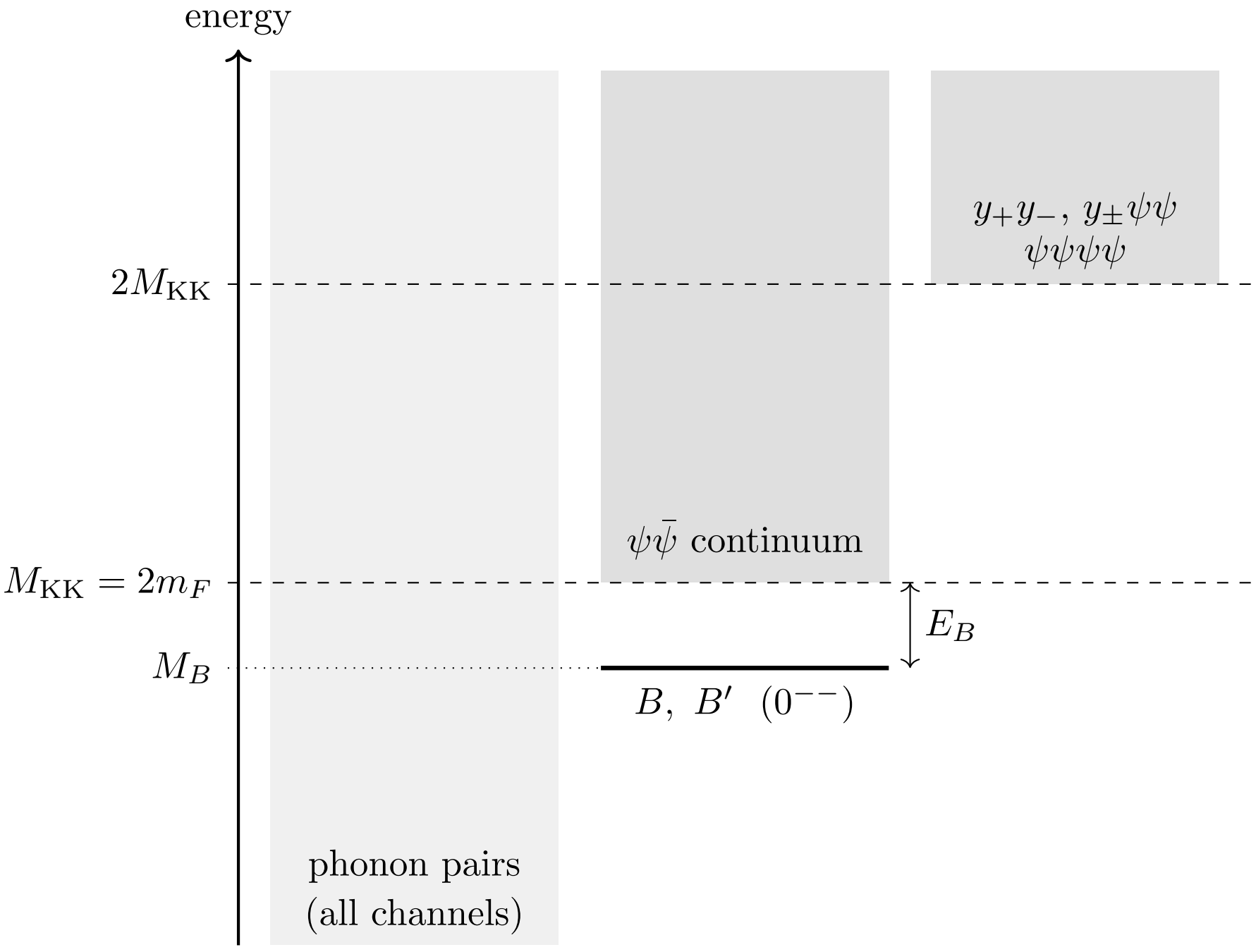
\begin{figure}[h]
\centering
\begin{tikzpicture}[x=1cm,y=1cm,font=\small]
\draw[->,thick] (0,0) -- (0,8.4) node[above]{energy};
\fill[gray!12] (0.3,0) rectangle (3.0,8.2); \node[align=center] at (1.65,0.5) {phonon pairs\\(all channels)};
\fill[gray!25] (3.4,3.4) rectangle (6.1,8.2); \node[align=center] at (4.75,3.8) {$\psi\psib$ continuum};
\fill[gray!25] (6.5,6.2) rectangle (9.2,8.2);\node[align=center] at (7.85,6.9) {$y_+y_-$, $y_\pm\psi\psi$}; \node[align=center] at (7.85,6.5) {$\psi\psi\psi\psi$};
\draw[very thick] (3.4,2.6) -- (6.1,2.6) node[midway,below]{$B,\ B'$ \ ($0^{--}$)};
\draw[dashed] (-0.1,3.4) -- (9.6,3.4); \node[left] at (-0.1,3.4) {$\MKK=2m_F$};
\draw[dashed] (-0.1,6.2) -- (9.6,6.2); \node[left] at (-0.1,6.2) {$2\MKK$};
\draw[dotted] (-0.1,2.6) -- (3.4,2.6); \node[left] at (-0.1,2.6) {$M_B$};
\draw[<->] (6.3,2.6) -- (6.3,3.4); \node[right] at (6.3,3.0) {$E_B$};
\end{tikzpicture}
\caption{Schematic KK-neutral spectrum on the worldsheet at leading order in $x$ (not to scale) and for zero total momentum. The axion $B$ and its $R$-odd partner $B'$ lie $E_B$ below the two-fermion threshold. Not shown: the continua formed by each massive state recoiling against phonons, e.g.\ $BX$ and $BXX$ starting at $M_B$. We did not compute the bound states that may arise at the next threshold $2\MKK$, where we only indicate what type of states appear.}
\label{fig:levels}
\end{figure}

As a summary of this section, we show in figure~\ref{fig:levels} the first levels of the infinite volume spectrum of the WYM torelon at zero total momentum. The low energy regime is controlled by phonon pairs, whereas the axion bound state is the first resonance that may appear in phonon-phonon scattering. At higher energies, the WYM torelon contains a full tower of modes that can also couple to the phonons, starting with the continuum of unbound $\psi\bar{\psi}$ scattering states (both s-wave  and p-wave) above the threshold $2m_F = \MKK$. Beyond these, we also show the next threshold at $2\MKK$, where three types of KK neutral modes appear:
\begin{itemize}
\item Two-cigar-boson states $y_+y_-$ (with $y_\pm$ defined in~\eqref{ypm}), which belong to the $0^{++}$ scalar channel;
\item States with one cigar boson and two fermions, $y_\pm\psi\psi$. These may be scalars ($J=0$) or vectors ($J=\pm 1$); 
\item Four-fermion states, which lie either in the tensor channel ($J=\pm 2$), or the scalar channel ($J=0$)\footnote{Four-fermion states with $J=\pm1$ are not KK neutral. Indeed, an SO(4) singlet contains an even number of $SU(2)_L$ doublets ($a$ or $\bar{a}$) and an even number of $SU(2)_R$ doublets ($b$ or $\bar{b}$). In particular, we may write $N_a+N_{\bar{a}} = 2p_a$, with $p_a\in\{0,1,2\}$. By~\eqref{eq:species}, we also have that $J+n = N_a-N_{\bar{a}}$, which, combined with the previous identity, implies $J+n = 2(N_a-p_a)$. In particular, $J$ has to be 0 or $\pm 2$ for $n=0$, while $J=\pm1$ states have KK charge $n$ non-zero.}. 
\end{itemize}
These channels may admit bound states or not, which can be determined by solving the corresponding multi-body Schr\"odinger equations. We leave this for future work (see the outlook below).

\section{Discussion and outlook}\label{sec:outlook}

We have studied the worldsheet theory of the confining string in the Witten--Yang--Mills model at large 't~Hooft coupling, in order to see which features of the lattice spectrum of flux tubes can be understood from the string side of the holographic correspondence. Our approach was to treat the string at the tip of the cigar as a weakly coupled two-dimensional field theory, with interactions controlled by $x=\MKK^2/\sigma_s=27\pi/2\lambda$. We looked for its massive KK-neutral states, which are the holographic counterparts of the massive excitations seen on the lattice.

The free worldsheet theory has no KK-neutral massive particle: the cigar bosons and the GS fermions all carry KK charge. Massive glue-sector excitations must therefore be bound states. In particular the lightest KK neutral modes arise from two-fermion states. A symmetry of the static string, the rotation by $\pi$ in the four transverse planes, forbids all vertices with an odd number of bosons, so the interaction between two fermions near threshold is a pure contact term. 

We computed the two-fermion contact vertex from Wulff's GS action to order $\Theta^4$. It vanishes in all KK-charged channels, and is most attractive in the KK-neutral pseudoscalar channel. The resulting bound state has the quantum numbers of the worldsheet axion, and its decay into two phonons is described exactly by the self-intersection coupling of the axionic string, with $Q/(m_a\ls)=\sqrt{15}/12$ independently of $\lambda$ (larger than the lattice value by a factor of about $1.6$). The axion is the only KK-neutral state below the two-fermion threshold that couples to phonon pairs. In this sense the model reproduces the main qualitative feature seen on the lattice: a unique axionic resonance as the first gapped state coupled to the phonons. Quantitatively, matching the axion mass requires $\lambda\simeq12$, where the expansion in $x$ is not under control.

Let us emphasize that the holographic model presented in this work suggests that the axionic mode on the QCD confining string is a composite particle, arising as a bound state of worldsheet fermions.  The success of a single narrow axion on the lattice~\cite{Athenodorou:2024loq} indicates that, in this composite scenario, the continuum of the axion's constituents (the analogue of the $\psi\psib$ continuum) should lie well above the axion mass $m_a$. In the WYM model this would correspond to strong binding, which is plausible since we found that the lattice result for the axion mass cannot be fitted within the weak binding regime ($x\ll 1$). This also has implications for the TBA approach of~\cite{Dubovsky:2013ira,Dubovsky:2014fma,Dubovsky:2015zey}, since a single-species TBA is not adequate anymore above the two-fermion threshold, and a coupled-channel treatment of $XX$ and $\psi\psib$ states is needed there.

Several directions follow.
\begin{itemize}
\item \emph{Next-to-leading order.} The $O(x)$ corrections to $m_a$ and $Q$ require one loop in the binding kernel and in the annihilation amplitude. They could bring $Q/(m_a\ls)$ closer to the lattice value, although at $x\approx3.4$ the result would indicate a trend rather than a converged prediction.

\item \emph{The next resonances.} The next KK-neutral states that couple to phonon pairs appear near twice the axion mass (figure~\ref{fig:levels}): four-fermion states, which include pairs of axions, and pairs of cigar bosons. Whether they bind can be determined by solving the corresponding few-body problems with the contact interactions computed here. The answer is sensitive to the partner $B'$ of the axion, which is degenerate with it at this order because $N_b$ is conserved. Whether $B'$ is lifted at higher order, or belongs to the KK sector, will affect the two-axion interaction, which the lattice data suggest is weakly repulsive~\cite{Athenodorou:2024loq}.

\item \emph{k-strings.}  The same analysis can be repeated for $k$-strings, the flux tubes between sources in the $k$-index antisymmetric representation, whose ground states have also been computed on the lattice~\cite{Athenodorou:2010cs}. Holographically, a $k$-string is a bound state of $k$ fundamental strings. For $k/N$ fixed at large $N$ it is described by a D-brane with $k$ units of induced fundamental-string charge, wrapping a sphere in the internal space~\cite{Herzog:2001kq,Herzog:2002fs}. In the WYM model, the natural analogue is a D4-brane at the tip wrapping an $S^3\subset S^4$, with $k$ units of electric flux on its worldvolume. The one-loop fluctuations of such branes, which give the L\"uscher term of the $k$-string, have been studied in~\cite{PandoZayas:2008hw}. The threshold interactions, and whether an axion-like bound state forms, could then depend on $k/N$.

\item \emph{Three-dimensional WYM.} The same analysis can be carried out in Witten's model of three-dimensional Yang--Mills theory from D3-branes~\cite{Witten:1998zw}, and compared with the $D=2+1$ lattice data, where DFG found massive scalar resonances on the worldsheets of $k$-strings~\cite{Dubovsky:2014fma}. 

\item \emph{Open strings.} With flavour D8-branes~\cite{Sakai:2004cn}, the same worldsheet theory describes open flux tubes ending on quarks. The axion should then appear in the spectrum of mesons on Regge trajectories, which may provide another testing ground.
\end{itemize}

\acknowledgments
I thank Javier Subils, Pedro Vicente Marto and David Mateos for interesting discussions on this topic. This project has received funding from the European Union's Horizon Europe research and innovation programme under the Marie Sk{\l}odowska-Curie grant agreement No~101210184.

\appendix
\section{Conventions and notation}\label{app:conventions}

\paragraph{Metric, indices and forms.} The metric is mostly plus. Orthonormal frame indices are $a,b,c,\ldots\in\{0,\dots,9\}$, with $\mu,\nu\in\{0,\dots,3\}$ along the D4-branes, $i,j\in\{2,3\}$ transverse to the string in four dimensions, $p,q\in\{4,5\}$ on the cigar and $I,J,K,L\in\{6,\dots,9\}$ on $S^4$. Worldsheet indices are $\alpha,\beta,\gamma\in\{0,1\}$; in static gauge at the tip they coincide with the frame indices $0,1$, and $\Gamma_\alpha$ denotes $\Gamma_{a=\alpha}$. We use $\varepsilon^{01}=+1$, and for one-forms $X,Y$ on the worldsheet
\begin{equation}
\int X\wedge Y=\int d^2\sigma\,\varepsilon^{\alpha\beta}X_\alpha Y_\beta \quad,\quad \int{*X}\wedge Y=\int d^2\sigma\sqrt{-h}\,h^{\alpha\beta}X_\alpha Y_\beta\,.
\end{equation} 
The spin connection $\omega^a{}_b$ is defined by the identity 
\begin{equation}
de^a+\omega^a{}_b\wedge e^b=0\,,
\end{equation}
with $e^a$ the vielbein, and is such that the covariant derivative acts as $\nabla=d+\frac14\omega_{ab}\Gamma^{ab}$ on spinors. The Riemann tensor is positive on spheres, $R_{abab}>0$ (so that Wulff's convention in \cite{Wulff:2013kga} is $R^{\rm W}_{abcd}=-R_{abcd}$).

\paragraph{Gamma matrices.} The $32\times32$ gamma matrices are real (Majorana representation),
\begin{equation}
\label{Gexp}
\Gamma^0=i\tau_2\otimes1_{16}\,,\qquad \Gamma^1=\tau_1\otimes1_{16}\,,\qquad \Gamma^{k+1}=\tau_3\otimes\gamma^k\quad(k=1,\dots,8)\,,
\end{equation}
where $\gamma^k$ are real symmetric $16\times16$ gamma matrices of $SO(8)$ and $\tau_{1,2,3}$ are the Pauli matrices. They satisfy the Clifford algebra
\begin{equation}
\label{clifford} \{\Gamma^a,\Gamma^b\}=2\eta^{ab}\,.
\end{equation}
The chirality matrix is $\Gamma_{11}=\Gamma^0\Gamma^1\cdots\Gamma^9$, which in the representation~\eqref{Gexp} reads
\begin{equation}\label{eq:G11explicit}
\Gamma_{11}=\tau_3\otimes\gamma_9\,,\qquad \gamma_9\equiv\gamma^1\gamma^2\cdots\gamma^8\,.
\end{equation}
In addition to $\Gamma_{11}$, we use in several places the following set of matrices
\begin{equation}
\label{otherG} 
\Gt=\Gamma^{6789}=1\otimes\gamma^{5678}\,,\qquad \Gamma^{01}=\tau_3\otimes1\,,\qquad \Gk=\Gamma^{23456789}=1\otimes\gamma_9\,,
\end{equation}
where $\Gamma^{a_1\cdots a_k}=\Gamma^{[a_1}\cdots\Gamma^{a_k]}$ denotes the antisymmetrised product with unit weight (for distinct indices it is simply the product). The charge-conjugation matrix is
\begin{equation}
\label{C0} C=\Gamma^0\,,
\end{equation}
which obeys $C^2=-1$. Our notation for spinor bilinears is such that 
\begin{equation}
\label{spbi} \Theta X\Theta'\equiv\Theta^TCX\Theta'\,,
\end{equation}
which corresponds to lowering spinor indices with $C$, and raising them with $C^{-1} = -C$:
\begin{equation}
\label{spbiInd} X_{\underline\beta}=X^{\underline\alpha}C_{\underline{\alpha\beta}} \quad,\quad X^{\underline\beta} = C^{\underline{\alpha\beta}}X_{\underline\alpha} = -C_{\underline{\alpha\beta}}X_{\underline\alpha} \,.
\end{equation}

Finally, it will be useful to note that, in eleven-dimensional notation, with $\Gamma^{10}\equiv\Gamma_{11}$, the matrices $C\Gamma^{a_1\cdots a_k}$ are antisymmetric for $k=0,3,4$ and symmetric for $k=1,2,5$, as in appendix~A of~\cite{Wulff:2013kga}. Also note that, for Grassmann-valued $\Theta$, only the antisymmetric part of $CX$ contributes to $\Theta X\Theta$.

\paragraph{Units.} Unless stated otherwise, intermediate formulae in sections~\ref{sec:worldsheet}--\ref{sec:axion} are in tip units, $L=1$, in which $\MKK=\frac32$ and $T=\sigma_s=\lambda/6\pi$ (Sec.~\ref{sec:background}). Final results are expressed through $\MKK$, $\sigma_s$ and $x$, which removes the dependence on this choice.

\paragraph{Superspace definitions.} Type IIA superspace is parametrized by the coordinates
\begin{equation}
Z^M\equiv(X^m,\Theta^{\underline\mu})\,,
\end{equation}
with ten bosonic and 32 fermionic directions. A frame on superspace is a set of one-forms
\begin{equation}
E^A=dZ^ME_M{}^A(Z\,,
\end{equation}
with tangent index $A=(a,\underline\alpha)$, where $a=0,\dots,9$ is a vector index and $\underline\alpha=1,\dots,32$ a spinor index. Its bosonic components $E^a$ form the bosonic supervielbein, and its fermionic components $E^{\underline\alpha}$ the spinor supervielbein. In~\eqref{eq:action},
\begin{equation}
E_\alpha{}^a=\partial_\alpha Z^ME_M{}^a\,,
\end{equation}
is the pull-back to the worldsheet. Likewise, the NSNS two-form superfield is written in components as  
\begin{equation}
B = \tfrac12 B_{MN} dZ^M\wedge dZ^N\,,
\end{equation}
whose worldsheet pull-back is 
\begin{equation}
B_{\alpha\beta} = \partial_\alpha Z^M\partial_\beta Z^N B_{MN}\,,
\end{equation}
so that 
\begin{equation}
\int B=\frac12\int d^2\sigma\,\varepsilon^{\alpha\beta}B_{\alpha\beta}\,.
\end{equation}
At $\Theta=0$, $E^a$ reduces to the ordinary vielbein $e^a$ of the background and $B$ to the ordinary NSNS two-form $B^{(0)}$. 

The $\Theta$-dependence of $E^A$ and $B$ is not arbitrary, as it is constrained by the superspace torsion constraints. In terms of the spin connection superfield $\Omega_A{}^B$, the torsion two-form is  
\begin{equation}
T^A=dE^A+E^B\Omega_B{}^A\,,
\end{equation}
and the constraints require its components with two spinor indices, as well as those of $H=dB$, to take their flat-superspace form. These are the conditions for the GS action to be $\kappa$-symmetric~\cite{Witten:1985nt,Grisaru:1985fv}, and coincide with the constraints that make type~II superspace equivalent to on-shell supergravity~\cite{Carr:1986tk,Howe:1983sra}
\begin{equation}\label{eq:torsion-constraints}
T_{\underline{\alpha\beta}}{}^c=-i\,(C\Gamma^c)_{\underline{\alpha\beta}}\,,\qquad H_{\underline{\alpha\beta}c}=-i\,(C\Gamma_c\Gamma_{11})_{\underline{\alpha\beta}}\,,
\end{equation}
with the remaining components at this mass dimension\footnote{The mass dimension of a component is that of the superform, plus $1$ for each lower vector index and $\frac12$ for each lower spinor index. $T^a$ has the dimension $-1$ of $E^a$, and $H=dB$ has dimension $-2$, since $T\int B$ is dimensionless. \eqref{eq:torsion-constraints} are therefore dimension-zero components.} set to zero~\cite{Carr:1986tk,Howe:1983sra,Wulff:2013kga}. The components of higher mass dimension then follow from the Bianchi identities 
\begin{equation}
dT^A+T^B\Omega_B{}^A=E^BR_B{}^A \quad,\quad dH=0\,,
\end{equation} 
with $R_B{}^A$ the super-Riemann curvature two-form.


\section{Details on discrete symmetries}\label{app:symmetries}

This appendix provides some additional details on the derivation of the discrete symmetries of the WYM torelon configuration listed in section~\ref{sec:setting}. To identify these symmetries, it is useful to start from the eleven-dimensional M-theory uplift of type IIA, which contains an eleven dimensional metric and 3-form $C_3$ as bosonic dynamical fields, with action 
\begin{equation}
	\label{D1} S_{11,\text{bos}} = \frac{1}{2\kappa_{11}^2}\left[\int d^{11}x\sqrt{-g}\left(R-
	\frac{1}{2}(d C_3)^2\right)-\frac{1}{6}\int C_3\wedge dC_3\wedge dC_3\right] \, .
\end{equation}
These fields reduce to the type IIA fields upon reduction on the M-theory cycle: the ten-dimensional metric, dilaton $\phi$, the RR 1-form $C_1^{\text{IIA}}$ and 3-form $C_3^{\text{IIA}}$, and the NSNS 2-form $B$, with the precise map given by
\begin{equation}
	\nn ds_{11}^2=e^{-2\phi/3}ds_{10}^2+e^{4\phi/3}(dx^{10}+C_1^{\text{IIA}})^2 
\end{equation}
\begin{equation}
	\label{D2} (C_3^{\text{IIA}})_{mnp} = (C_3)_{mnp} \quad,\quad B_{mn} = (C_3)_{mn,10}\,,
\end{equation}
where $m,n,p\in\{0,1,\dots,9\}$ are the ten-dimensional indices and $x^{10}$ is the coordinate along the M-theory cycle. Since the action \eqref{D1} contains the Chern--Simons term $C_3\wedge dC_3\wedge dC_3$, a reflection of $N$ coordinates is a symmetry only together with  
\begin{equation}
C_3\to(-1)^NC_3\,,
\end{equation}
on top of the tensor transformation. Let $N_{\rm out}$ be the number of reflected coordinates outside $S^4$, including $x^{10}$. Then $F_{6789}$ picks up $(-1)^{N_{\rm out}}$, and $B_{01}$ picks up $(-1)^N$ times $-1$ for each of the indices $0,1,10$ that is reflected. From this, we obtain the following actions for the reflection symmetries of interest:
\begin{center}
	\small
	\begin{tabular}{lcccc}
		\toprule
		bulk map & $N$ & $F_{6789}$ & $B_{01}$ & symmetry of the string?\\
		\midrule
		$x^2\to-x^2$ & 1 & $-$ & $-$ & no\\
		$x^2\to-x^2$, $\theta\to-\theta$ ($P_\perp$) & 2 & $+$ & $+$ & yes\\
		$x^1\to-x^1$ & 1 & $-$ & $+$ & no\\
		$x^1\to-x^1$, $x^{10}\to-x^{10}$ ($P_\parallel$) & 2 & $+$ & $+$ & yes\\
		$z^6$, $\theta$, $x^{10}$ reflected ($R$) & 3 & $+$ & $+$ & yes\\
		\bottomrule
	\end{tabular}
\end{center}
from which the symmetries of the torelon configuration can be read. Note that $P_\perp$ agrees with the parity of the Sakai--Sugimoto model, $(\vec x,z)\to(-\vec x,-z)$~\cite{Sakai:2004cn}.


\section{\texorpdfstring{Wulff's action to order $\Theta^4$}{Wulff's action to order Theta4}}\label{app:wulff}

This appendix collects some lengthy expressions that appear in Wulff's calculation for the GS action at order $\Theta^4$.

First, for completeness, we give the general expression for the gravitino field strength in presence of NSNS flux $H$, which is 
\begin{equation}\label{eq:Ufull}
\begin{aligned}
U_{ab}={}&\tfrac14\nabla_{[a}H_{b]cd}\Gamma^{cd}\Gamma_{11}+\tfrac14\nabla_{[a}\bS\Gamma_{b]}+\tfrac14\big(R_{abcd}-\tfrac12H_{ace}H_{bd}{}^e\big)\Gamma^{cd}\\
&+\tfrac1{32}\bS\Gamma_{[a}\bS\Gamma_{b]}-\tfrac1{32}H_{cd[a}\big(\bS\Gamma_{b]}\Gamma^{cd}+\Gamma^{cd}\bS\Gamma_{b]}\big)\Gamma_{11}\,,
\end{aligned}
\end{equation}
with $\bS$ the RR bispinor in \eqref{eq:S}. At the tip, \eqref{eq:Ufull} reduces to the expression in \eqref{eq:STU}, 
\begin{equation}
\label{Utip} U_{ab}=\tfrac14R_{abcd}\Gamma^{cd}+\tfrac1{64}\big[\bS\Gamma_a,\bS\Gamma_b\big]\,.
\end{equation}
The curvature part can be simplified by using that the Riemann tensor is diagonal in index pairs (see \eqref{eq:riemann}), so $\frac14R_{abcd}\Gamma^{cd}=\frac12R_{abab}\Gamma^{ab}$ (no index sum). Using that $\Gt\Gamma_a=\varepsilon_a\Gamma_a\Gt$, where $\varepsilon_a=+1$ off $S^4$ and $-1$ on it, the flux term in~\eqref{Utip} also becomes proportional to $\Gamma_{ab}$:  
\begin{equation}
\tfrac1{64}\big[\bS\Gamma_a,\bS\Gamma_b\big]=\frac{9}{64}(\varepsilon_a+\varepsilon_b)\Gamma_{ab}\,.
\end{equation}
The coefficients of $\Gamma_{ab}$ for each component $U_{ab}$ can then be computed by substituting the expression for the Riemann tensor at the tip, equation \eqref{eq:riemann}. The results are listed in table~\ref{tab:U}. 
\begin{table}[h]
	\centering\small
	\begin{tabular}{lccc}
		\toprule
		$(a,b)$ & curvature part & flux part & $U_{ab}$\\
		\midrule
		$\mu,\nu\in\{0,\dots,3\}$ & $0$ & $+\frac9{32}$ & $\frac9{32}\Gamma_{\mu\nu}$\\
		$\mu\in\{0,\dots,3\}$, $p\in\{4,5\}$ & $-\frac9{16}$ & $+\frac9{32}$ & $-\frac9{32}\Gamma_{\mu p}$\\
		$(4,5)$ & $+\frac34$ & $+\frac9{32}$ & $\frac{33}{32}\Gamma_{45}$\\
		$p\in\{4,5\}$, $I\in\{6,\dots,9\}$ & $-\frac3{16}$ & $0$ & $-\frac3{16}\Gamma_{pI}$\\
		$\mu$, $I$ & $0$ & $0$ & $0$\\
		$I,J\in\{6,\dots,9\}$ & $+\frac12$ & $-\frac9{32}$ & $\frac7{32}\Gamma_{IJ}$\\
		\bottomrule
	\end{tabular}
	\caption{Components of the gravitino field strength $U_{ab}$ at the tip, as coefficients of $\Gamma_{ab}$.}
	\label{tab:U}
\end{table}

Next, recalling~\eqref{spbiInd} for the definition of row spinors, the order $\Theta^2$ matrices $\sM,\tilde{\sM},\sN$ are given by 
\begin{gather}
\sM^{\underline\alpha}{}_{\underline\beta}=\tfrac12(\Theta\bT\Theta)\,\delta^{\underline\alpha}{}_{\underline\beta}-\tfrac12(\Theta\Gamma_{11}\bT\Theta)\,(\Gamma_{11})^{\underline\alpha}{}_{\underline\beta}+\Theta^{\underline\alpha}(\bT\Theta)_{\underline\beta}+(\Gamma^a\bT\Theta)^{\underline\alpha}(\Theta\Gamma_a)_{\underline\beta}\,,\\
\tilde\sM=\Gamma_{11}\sM\Gamma_{11}\,,\qquad
\sN=\sM+\tilde\sM+\tfrac i8(\bS\Gamma^a\Theta)(\Theta\Gamma_a)-\tfrac i{16}(\Gamma^{ab}\Theta)(\Theta\Gamma_a\bS\Gamma_b)\quad(+\,H\text{ terms})\,,
\end{gather}
where $\bT$ is the dilatino operator \eqref{eq:bT}, and we do not show $H$-dependent terms here. Note that in Wulff's paper $\sN$ is denoted $\mathcal M$.

Finally, for $H=0$ and in terms of the various operators and matrices introduced above, the cubic part of the supervielbein is expressed as
\begin{equation}\label{eq:E3}
\begin{aligned}
E^{(3)}={}&\tfrac16\,\sN\,\cD\Theta+\tfrac1{96}\,e^a(\sM+\tilde\sM)\bS\Gamma_a\Theta+\tfrac1{96}\,e^a\,\Theta\Gamma_a(\sM+\tilde\sM)\tilde\bS C\\
&-\tfrac i{24}e^c\,\Gamma^{ab}\Theta\;\Theta\Gamma_cU_{ab}\Theta+\tfrac i{24}e^c\,\Gamma^{ab}\Theta\;\Theta\Gamma_aU_{bc}\Theta\\
&+\tfrac i{24}e^c\,\Gamma^{ab}\Gamma_{11}\Theta\;\Theta\Gamma_c\Gamma_{11}U_{ab}\Theta+\tfrac i{24}e^c\,\Gamma^{ab}\Gamma_{11}\Theta\;\Theta\Gamma_a\Gamma_{11}U_{bc}\Theta\\
&-\tfrac i{48}e^c\,U_{ab}\Theta\;\Theta\Gamma_c{}^{ab}\Theta+\tfrac i{48}e^c\,\Gamma_{11}U_{ab}\Theta\;\Theta\Gamma_c{}^{ab}\Gamma_{11}\Theta\,,
\end{aligned}
\end{equation}
where $\tilde\bS=\Gamma_{11}\bS\Gamma_{11}=\bS$ in type IIA.

\section{One and two-fermion states}\label{app:twoparticle}

This appendix collects several details related to the one and two-fermion states in section~\ref{sec:axion}. It includes the explicit polarisations $u_A$ of the fermions at rest in section \ref{sec:reps}, the classification of two-fermion states (table \ref{tab:channels}), the action of the discrete symmetries on them, and the derivation of the pair-annihilation matrix element of section~\ref{sec:Q}.

\subsection{Explicit spinor polarizations}

With the gamma matrices of appendix~\ref{app:conventions},
\begin{equation}
\Gamma^0=i\tau_2\otimes1_{16}\quad,\quad \Gamma^1=\tau_1\otimes1_{16}\quad,\quad  \Gamma^{k+1}=\tau_3\otimes\gamma^k\,,
\end{equation} 
the matrices relevant at the tip factorise as
\begin{equation}\label{eq:factorised}
C=i\tau_2\otimes1\,,\quad \Gamma^{01}=\tau_3\otimes1\,,\quad \Gk=\Gamma^{2\cdots9}=1\otimes\gamma_9\,,\quad \Gt=1\otimes\gamma^{5678}\,,\quad \Gamma_{11}=\tau_3\otimes\gamma_9,
\end{equation}
where $\gamma_9=\gamma^1\cdots\gamma^8$ is the $SO(8)$ chirality and the index $k$ of $\gamma^k$ corresponds to the target direction $k+1$. The generators of section~\ref{sec:symmetries} act only on the second factor: 
\begin{equation}
\label{fs1} J=\frac i2 1\otimes\gamma^{12}\,,\qquad n=\frac i2 1\otimes\gamma^{34}\,, 
\end{equation}
and the $SO(4)$ Cartan generators are 
\begin{equation}
\label{fs2} J_{56}=\frac i2 1\otimes\gamma^{56}\,,\quad J_{78}=\frac i2 1\otimes\gamma^{78}\,.
\end{equation} 
These four commuting matrices have eigenvalues $\pm\frac12$, and admit $2^4=16$ joint eigenvectors which are non-degenerate. We denote by $\eta(J,n,s_{67},s_{89})\in\mathbb C^{16}$ the unit eigenvector with eigenvalues $(J,n,s_{67},s_{89})$. Then, using \eqref{fs1}-\eqref{fs2}, we find that the chiralities in \eqref{eq:factorised} act on $\eta$ as
\begin{equation}\label{eq:chiralities}
\gamma_9\,\eta=16\,J\,n\,s_{67}\,s_{89}\;\eta\,,\qquad \gamma^{5678}\eta=-4\,s_{67}\,s_{89}\;\eta\,.
\end{equation}
From \eqref{eq:factorised}, we also see that the $\kappa$-gauge~\eqref{eq:kgauge} imposes $\gamma_9=-1$, and that the $\Gt$ eigenvalue is
\begin{equation}
\label{eq:s} s=-4s_{67}s_{89}\,.
\end{equation} 
For $s=+1$ ($s_{67}=-s_{89}$) the $\kappa$-gauge thus requires $J=n$, and for $s=-1$ ($s_{67}=s_{89}$) it requires $J=-n$. This reproduces the species of~\eqref{eq:species}:
\begin{equation}\label{eq:etaA}
\begin{array}{llll}
\eta_{a1}=\eta(\frac12,\frac12,\frac12,-\frac12)\,,&\eta_{a2}=\eta(\frac12,\frac12,-\frac12,\frac12)\,,&\eta_{b1}=\eta(\frac12,-\frac12,\frac12,\frac12)\,,&\eta_{b2}=\eta(\frac12,-\frac12,-\frac12,-\frac12)\,,\\[2pt]
\eta_{\bar a\alpha}=\eta_{a\alpha}^*\,,&&\eta_{\bar b\alpha}=\eta_{b\alpha}^*\,.&
\end{array}
\end{equation}
Since the $\gamma^k$ are real, complex conjugation reverses all four eigenvalues, so $\eta_{a\alpha}^*$ has the quantum numbers of $\bar a$. The second line in \eqref{eq:etaA} is a choice of phases, which we adopt. 

The positive-frequency polarizations $u_A$ can now be taken of the form
\begin{equation}
\label{eq:uA0} u_A = \xi_A\otimes\eta_A \, .
\end{equation} 
Substituting $\Theta=u\,e^{-im_Ft}$ into the free equation~\eqref{ff} at rest, 
\begin{equation}
\partial_t\Theta=m_F\Gamma^0\Gt\,\Theta\,,
\end{equation}
implies that $u$ obeys 
\begin{equation}
\label{eq:uA1} \Gamma^0\Gt\,u=-i\,u \, .
\end{equation}
With $\Gamma^0\Gt=i\tau_2\otimes\gamma^{5678}$, this becomes 
\begin{equation}
\label{eq:uA2} s_A\tau_2\xi_A = -\xi_A \,,
\end{equation}
where we used \eqref{eq:chiralities} and \eqref{eq:s}. 
Finally, using that $\tau_2(1,-is)^T=-s\,(1,-is)^T$, the solutions are found to take the form
\begin{equation}\label{eq:uA}
u_A=\xi_{s_A}\otimes\eta_A\,,\qquad \xi_s=\frac{1}{2\sqrt T}\begin{pmatrix}1\\-is\end{pmatrix},
\end{equation}
with $s_A=+1$ for $a,\bar a$ and $s_A=-1$ for $b,\bar b$. The normalisation is that of~\eqref{eq:nr}: on the physical subspace $K^0=i\frac T2(1-\Gk)=iT$, so~\eqref{eq:nr} requires $u_B^\dagger u_A=\delta_{AB}/(2T)$, which holds for \eqref{eq:uA}.\footnote{Remember that the negative energy solutions are $\bar u_A = u_A^*$.} 

The result \eqref{eq:uA} implies \eqref{eq:L0nr} as follows. From \eqref{eq:etaA} and \eqref{eq:uA}, we compute
\begin{equation}\label{eq:xi-bilinears}
\xi_s^T\xi_{s'}=\frac{1-ss'}{4T}\,,\qquad \eta_A^T\eta_B=\delta_{B\bar A}\,,
\end{equation}
where $\bar A$ is the antiparticle of $A$. Since $s_{\bar A} = s_A$, this implies
\begin{equation}
\label{pp} u_A^TK^0u_B= iT\, u_A^Tu_B = \frac i4 (1-s_A s_B)\delta_{B\bar A} =0 \,,
\end{equation}
so that the terms $\psi\psi$ and $\psib\psib$ of the kinetic term in \eqref{eq:LF} vanish identically.

\subsection{Two-fermion states}

A two-fermion internal state is $\sum_{A,B}\chi_{AB}\,\psi_A^\dagger\psi_B^\dagger|0\rangle$, and its quantum numbers are the sums of the one-particle ones. For an s-wave, $\chi$ is antisymmetric (28 states), while it is symmetric for a p-wave (36 states). Using  
\begin{equation}
\label{2pReps} (2,1)\otimes(2,1)=(1,1)\oplus(3,1)\quad,\quad (1,2)\otimes(1,2)=(1,1)\oplus(1,3)\quad,\quad (2,1)\otimes(1,2)=(2,2)\,,
\end{equation}
with the singlets antisymmetric and the triplets symmetric in the doublet indices, the states decompose as follows:
\begin{equation}\label{eq:pairs}
\begin{array}{lccccc}
\text{pair} & J & n & N_b & SO(4) & \text{s-wave}\,/\,\text{p-wave}\\\hline
aa,\ \bar a\bar a & \pm1 & \pm1 & 0 & (1,1)\,/\,(3,1) & 1+1\,/\,3+3\\
bb,\ \bar b\bar b & \pm1 & \mp1 & 2 & (1,1)\,/\,(1,3) & 1+1\,/\,3+3\\
a\bar a & 0 & 0 & 0 & (1,1)\oplus(3,1) & 4\,/\,4\\
b\bar b & 0 & 0 & 2 & (1,1)\oplus(1,3) & 4\,/\,4\\
ab,\ \bar a\bar b & \pm1 & 0 & 1 & (2,2) & 4+4\,/\,4+4\\
a\bar b,\ \bar ab & 0 & \pm1 & 1 & (2,2) & 4+4\,/\,4+4
\end{array}
\end{equation}
This gives $28$ s-wave and $36$ p-wave states, whose s-wave projection corresponds to table~\ref{tab:channels} in the main text. The KK-neutral states with $J=0$ that are $SO(4)$ singlets, i.e. the common null space of the total $J$, the total $n$ and the $SO(4)$ Casimir operators, are spanned in each class by the two singlets
\begin{equation}\nn
(a\bar a)_1=\chi_{a\bar a}\int d\sigma_1d\sigma_2\,\Psi(\sigma_1-\sigma_2)\,\psi_{a\alpha}^\dagger(\sigma_1)\psi_{\bar{a}\alpha}^\dagger(\sigma_2)|0\rangle\,,
\end{equation}
\begin{equation}\label{eq:singlets}
(b\bar b)_1=\chi_{b\bar b}\int d\sigma_1d\sigma_2\,\Psi(\sigma_1-\sigma_2)\psi_{b\alpha}^\dagger(\sigma_1)\psi_{\bar{b}\alpha}^\dagger(\sigma_2)|0\rangle\,,
\end{equation}
with $\chi$ anti-symmetric in the s-wave state and symmetric in the p-wave.

\subsection{Discrete symmetries}

We now discuss how the discrete symmetries of table~\ref{tab:discrete} act on the two singlet states \eqref{eq:singlets}.
A one-particle symmetry $\mathcal U$ is a real matrix that commutes with the $\kappa$ projector $\Gk$ and the free particle operator $\Gamma^0\Gt$ (see \eqref{eq:uA1}). It acts on the fermion labels as\footnote{The factor $2T$ is due to the normalization \eqref{eq:nr} for the polarizations $u_A$, which implies $u_B^\dagger u_A = \delta_{AB}/(2T)$.} 
\begin{equation}
\label{d1} \psi_A^\dagger\to\sum_B\langle B|\mathcal U|A\rangle\psi_B^\dagger =  \sum_B\left(2T\,u_B^\dagger\,\mathcal U\,u_A\right)\psi_B^\dagger\,,
\end{equation}
and on a pair as the tensor product. Since $\mathcal U$ is real, $\mathcal U\bar u_A=\overline{\mathcal Uu_A}$, so a symmetry that maps the $a$ doublet to a doublet with matrix $M$ maps the $\bar a$ doublet with $M^*$. Using~\eqref{eq:factorised}, on the physical subspace:
\begin{itemize}
\item $P_\perp=\Gamma^2\Gamma^5=1\otimes\gamma^1\gamma^4$ anticommutes with $\gamma^{12}$ and $\gamma^{34}$ and commutes with $\gamma^{56}$, $\gamma^{78}$. From \eqref{fs1}-\eqref{fs2}, $P_\perp$ thus maps $a\leftrightarrow\bar a$ and $b\leftrightarrow\bar b$. On an $(a\bar a)$ or $(b\bar b)$ pair it therefore transposes the internal wavefunction in \eqref{eq:twobody}, $\chi\to\chi^T$, so that
\begin{equation}\label{eq:Pperp-pair}
P_\perp=-1\ \ \text{(s-wave, $\chi^T=-\chi$)}\,,\qquad P_\perp=+1\ \ \text{(p-wave, $\chi^T=\chi$)}\,.
\end{equation}
\item $P_\parallel=\Gamma^1\Gamma_{11}=-i\tau_2\otimes\gamma_9=i\tau_2\otimes1$ on physical spinors, acts on the polarization in~\eqref{eq:uA} as
\begin{equation}
\label{Ppu} P_\parallel u_A=-is_Au_A\,.
\end{equation}
On a pair $AB$ it gives $-s_As_B$, and in particular for a pair with the same $\Gt$ this is $-s_A^2=-1$. Taking also into account the parity of the relative wavefunction under $\sigma\to-\sigma$, we find that the action on the singlets \eqref{eq:singlets} is:
\begin{equation}\label{eq:Ppar-pair}
P_\parallel=-1\ \ \text{(s-wave)}\,,\qquad P_\parallel=+1\ \ \text{(p-wave)}\,.
\end{equation}
\item $R=\Gamma^6\Gamma^5\Gamma_{11}=\tau_3\otimes\gamma^4\gamma^5$ on physical spinors maps $\xi_s\to\xi_{-s}$ and, since $\gamma^4\gamma^5$ anticommutes with $\gamma^{34}$ and $\gamma^{56}$, maps $a$ to $b$. This means that the action of $R$ on the $a$ polarizations takes the form  
\begin{equation}
\label{Rua} Ru_{a\alpha}=\sum_\beta M_{\alpha\beta}u_{b\beta} \quad,\quad Ru_{\bar a\alpha}=\sum_\beta M^*_{\alpha\beta}u_{\bar b\beta}\,,
\end{equation}
with $M$ unitary. Hence 
\begin{equation}
\label{Ru2} \sum_\alpha\psi_{a\alpha}^\dagger\psi_{\bar a\alpha}^\dagger\to\sum_{\beta\gamma}(M^TM^*)_{\beta\gamma}\psi_{b\beta}^\dagger\psi_{\bar b\gamma}^\dagger=\sum_\beta\psi_{b\beta}^\dagger\psi_{\bar b\beta}^\dagger\,,
\end{equation}
and
\begin{equation}\label{eq:R-pair}
R\,(a\bar a)_1=(b\bar b)_1\,,\qquad R\,(b\bar b)_1=(a\bar a)_1\,.
\end{equation}
\end{itemize}
These results prove~\eqref{eq:parities} and~\eqref{eq:Rstates} in the main text.

\subsection{The pair-annihilation matrix element}
The operator $\mathcal B=\Theta\Gamma^{0145}\Theta$ of~\eqref{eq:jacobian} contains 
\begin{equation}
C\Gamma^{0145}=-\Gamma^1\Gamma^{45}=-\tau_1\otimes\gamma^{34}\,.
\end{equation}
The part that annihilates two fermions is 
\begin{equation}
\label{b1} \mathcal{B}\big|_{\psi\psi} = \sum_{A,B}(u_A^TC\Gamma^{0145}u_B)\,\psi_A\psi_B\,,
\end{equation} 
with, using~\eqref{eq:xi-bilinears} and $\gamma^{34}\eta_B=-2in_B\eta_B$,
\begin{equation}
u_A^TC\Gamma^{0145}u_B=-\big(\xi_{s_A}^T\tau_1\xi_{s_B}\big)\big(\eta_A^T\gamma^{34}\eta_B\big)=\frac{s_A\,n_B}{T}\,\delta_{B\bar A}\,.
\end{equation}
Summing over $A$, with $s_an_{\bar a}=s_bn_{\bar b}=-\frac12$, we find
\begin{equation}\label{eq:Bpsipsi}
\mathcal B\big|_{\psi\psi}=-\frac1T\sum_{\alpha=1,2}\big(\psi_{a\alpha}\psi_{\bar a\alpha}+\psi_{b\alpha}\psi_{\bar b\alpha}\big)\,.
\end{equation}
$\mathcal B$ therefore annihilates only KK-neutral $SO(4)$-singlet pairs, with equal weights in the $a\bar a$ and $b\bar b$ sectors. 

Now define the normalised internal states as 
\begin{equation}
\label{abbp} \alpha_{B} = \frac12\sum_\alpha(\psi_{a\alpha}^\dagger\psi_{\bar a\alpha}^\dagger+\psi_{b\alpha}^\dagger\psi_{\bar b\alpha}^\dagger)|0\rangle \quad,\quad \alpha_{B'} = \frac12\sum_\alpha(\psi_{a\alpha}^\dagger\psi_{\bar a\alpha}^\dagger-\psi_{b\alpha}^\dagger\psi_{\bar b\alpha}^\dagger)|0\rangle\,,
\end{equation} 
where the two creation operators are evaluated at the same location. Using that
\begin{equation}\nn
\langle0|\psi_C\psi_D\psi_A^\dagger\psi_B^\dagger|0\rangle=\delta_{DA}\delta_{CB}-\delta_{CA}\delta_{DB}\,,
\end{equation}
we find
\begin{equation}\label{eq:matrixelement}
\langle0|\mathcal B|\alpha_B\rangle=-\frac1{2T}\sum_{\alpha}\big[(-1)+(-1)\big]=\frac2T=\frac{4\MKK}{3\sigma_s}\,,\quad \langle0|\mathcal B|\alpha_{B'}\rangle=0\,,
\end{equation}
where in the last step we used tip units, $\MKK=\frac32$ and $\sigma_s=T$. This corresponds to the result \eqref{melt} for the matrix element of $\mathcal B$ with the $R$-even internal state, together with zero coupling to the $R$-odd state.


\section{The threshold interaction term by term}\label{app:contact}

This appendix gives the explicit form of each order-$\Theta^4$ term in the GS action \eqref{eq:S4final} when substituting the non-relativistic spinor ansatz \eqref{eq:nr} at threshold. From this we compute the contribution of each term to the contact interaction in each two-fermion channel.

\subsection{Threshold rules}

At the tip, in static gauge, the induced vielbein and metric are flat
\begin{equation}
	\label{th1} e_\alpha{}^a=\delta_\alpha^a\quad,\quad g_{\alpha\beta}=\eta_{\alpha\beta}\,,
\end{equation}
and the spin connection vanishes (see \eqref{eq:vielbein-tip}-\eqref{eq:omega-tip}). Free fermions at rest obey equation~\eqref{eq:Dthreshold}, which can be written as
\begin{equation}
	\label{F0} \cD_\alpha\Theta=\mathsf A_\alpha\Theta \, ,
\end{equation} 
with 
\begin{equation}
	\mathsf A_0=\tfrac38\,\Gamma^0\Gt\,,\qquad \mathsf A_1=\tfrac38\,\Gamma^1\Gt\,.
\end{equation}
Then from \eqref{eq:Ea}, the quadratic supervielbein $E^{(2)}$ reduces to 
\begin{equation}
	\label{F1} E^{(2)a}_\alpha=\frac i2\,\Theta\Gamma^a\mathsf A_\alpha\Theta \,,
\end{equation}
so that the supermetric in \eqref{expG2} takes the form
\begin{equation}
	\label{F2} G^{(2)}_{\alpha\beta}=\frac i2\big(\Theta\Gamma_\alpha\mathsf A_\beta\Theta+\Theta\Gamma_\beta\mathsf A_\alpha\Theta\big) \, .
\end{equation} 
The cubic supervielbein $E^{(3)}_\beta$ can be read from~\eqref{eq:E3}, substituting $e_\beta{}^a\to\delta^a_\beta$ and $\cD_\beta\Theta\to\mathsf A_\beta\Theta$, and with the tip values~\eqref{eq:STU} of $\bS$, $\bT$ and $U_{ab}$. 

\subsection{Decomposition of the quartic Lagrangian}

With the rules of the previous subsection, the order-$\Theta^4$ Lagrangian~\eqref{eq:L4} splits into five terms, each a quartic form in $\Theta$ with constant matrices:
\begin{align}
	\text{(i)}\quad&\cL_{\rm (i)}=-T\,\eta^{\alpha\beta}\,\tfrac i4\,\Theta\Gamma_\alpha E^{(3)}_\beta &&\text{NG: } e\cdot E^{(4)}\,,\nn\\
	\text{(ii)}\quad&\cL_{\rm (ii)}=\tfrac T8\,\eta^{\alpha\beta}\,\big(\Theta\Gamma^a\mathsf A_\alpha\Theta\big)\big(\Theta\Gamma_a\mathsf A_\beta\Theta\big) &&\text{NG: } E^{(2)}\cdot E^{(2)}\,,\nn\\
	\text{(iii)}\quad&\cL_{\rm (iii)}=-T\Big[\tfrac18\big(\eta^{\alpha\beta} G^{(2)}_{\alpha\beta}\big)^2-\tfrac14\, G^{(2)}_{\alpha\beta}\, G^{(2)\alpha\beta}\Big] &&\text{NG: } (G^{(2)})^2\,,\nn\\
	\text{(iv)}\quad&\cL_{\rm (iv)}=-\tfrac T8\,\varepsilon^{\alpha\beta}\big(\Theta\Gamma^a\mathsf A_\alpha\Theta\big)\big(\Theta\Gamma_a\Gamma_{11}\mathsf A_\beta\Theta\big) &&\text{WZ: } \Theta\Gamma^a\cD\Theta\,\Theta\Gamma_a\Gamma_{11}\cD\Theta\,,\nn\\
	\text{(v)}\quad&\cL_{\rm (v)}=T\,\varepsilon^{\alpha\beta}\,\tfrac i4\,\Theta\Gamma_\alpha\Gamma_{11}E^{(3)}_\beta &&\text{WZ: } e\cdot\Theta\Gamma\Gamma_{11}E^{(3)}\,.\label{tabterms}
\end{align}
Here indices are raised with $\eta^{\alpha\beta}$, and we used $\frac12\varepsilon^{\alpha\beta}(X\wedge Y)_{\alpha\beta}=\varepsilon^{\alpha\beta}X_\alpha Y_\beta$. 

Each term is reduced to a contact matrix as explained in section~\ref{sec:binding}: we substitute the non-relativistic expansion~\eqref{eq:nr}, keep the monomials with two $\psi$'s and two $\psib$'s, map them to operators with~\eqref{eq:fock}, read off the coefficients $\mathcal W$ of~\eqref{eq:Hint}, and find the eigenvalues of $W$ in the channels of table~\ref{tab:channels}. Terms (i)--(v) are evaluated in turn below. In the intermediate steps we give the eigenvalues of the operators to which the terms of $\cL$ map, in units of $x$. The vertex $v$, an eigenvalue of $W$, is obtained from them with $\mathcal H=-\cL$, i.e.\ with the opposite sign, in table~\ref{tab:pieces}.

\subsubsection{Terms (ii)--(iv).}
The terms that do not involve $E^{(3)}$ are rather easy to evaluate in closed form. On physical spinors, the only non-vanishing bilinears are
\begin{equation}\label{eq:EE-threshold}
	\Theta\Gamma^0\mathsf A_0\Theta=-\tfrac38\,Y\,,\qquad \Theta\Gamma^1\mathsf A_1\Theta=\tfrac38\,Y\,,\qquad \Theta\Gamma_0\Gamma_{11}\mathsf A_1\Theta=\Theta\Gamma_1\Gamma_{11}\mathsf A_0\Theta=-\tfrac38\,Y\,,
\end{equation}
where
\begin{equation}
	\label{defY} Y\equiv\Theta\Gt\Theta\,,
\end{equation}
and $\mathsf A_\alpha$ was defined in~\eqref{F0}.
Indeed, for a transverse index $a=i$, $\Gamma^i$ anticommutes with $\Gk$ while $\mathsf A_\alpha$ commutes with it, so the bilinear $\Theta\Gamma^iA_\alpha\Theta$ pairs opposite eigenspaces of $\Gk$ and vanishes, as in section~\ref{sec:cubic}. For $a\in\{0,1\}$ the mixed bilinears $\Theta\Gamma^0A_1\Theta$ and $\Theta\Gamma^1A_0\Theta$ are proportional to $\Theta\Gamma^{01}\Gt\Theta$, which vanishes because $C\Gamma^{01}\Gt$ is symmetric (appendix~\ref{app:conventions}). For the bilinears with $\Gamma_{11}$ we used that $\Gamma_{11}=-\Gamma^{01}$ on physical spinors. 

In the non-relativistic expansion, by~\eqref{eq:uA} and~\eqref{eq:xi-bilinears}, $\bar u_A^TC\Gt u_B=-\frac i{2T}\delta_{AB}$ and $u_A^TC\Gt u_B=0$, so that
\begin{equation}\label{eq:Y}
	Y=-\frac iT\sum_A\psib_A\psi_A\,,\qquad Y^2=-\frac1{T^2}\Big(\sum_A\psib_A\psi_A\Big)^2\ \longmapsto\ -\frac{1}{T^2}\,\hat N(\hat N-1)\,,
\end{equation}
where $\hat N$ is the number operator and the last step corresponds to the normal ordered quantization~\eqref{eq:fock}. On every two-fermion state $\hat N(\hat N-1)=2$.

Using~\eqref{eq:EE-threshold}, the supermetric \eqref{F2} takes the form  
\begin{equation}
	\label{G2r} G^{(2)}_{00}=G^{(2)}_{11}=\frac{3i}8\,Y\,,\quad G^{(2)}_{01}=0\,,
\end{equation} 
and the three terms (ii), (iii) and (iv) in \eqref{tabterms} reduce to
\begin{gather}
	\cL_{\rm (ii)}=\frac T8\eta^{\alpha\beta}\eta_{\alpha\beta}\left(\frac38Y\right)^2=\frac{9T}{256}\,Y^2\,,\nn\\
	\cL_{\rm (iii)}=\frac T4\cdot2\Big(\frac{3i}8Y\Big)^2=-\frac{9T}{128}\,Y^2\,,\label{eq:terms-ii-iv}\\
	\cL_{\rm (iv)}=-\frac T8\Big[\varepsilon^{01}\Big(\frac38Y\Big)^2-\varepsilon^{10}\Big(\frac38Y\Big)^2\Big]=-\frac{9T}{256}\,Y^2\,.\nn
\end{gather}
With~\eqref{eq:Y}, each of them maps to a multiple of $\hat N(\hat N-1)$, and therefore gives the same number on every two-fermion state
\begin{equation}
	\label{v1} \cL_{\rm (ii)}\mapsto-\frac9{128T}=-\frac{x}{32}\,,\qquad \cL_{\rm (iii)}\mapsto\frac9{64T}=\frac{x}{16}\,,\qquad \cL_{\rm (iv)}\mapsto\frac9{128T}=\frac{x}{32}\,.
\end{equation}

\subsubsection{Terms (i) and (v)}

We now evaluate the two terms that contain $E^{(3)}$ by hand, in five steps. Throughout, $\Theta$ is physical, $\Gk\Theta=-\Theta$.

\paragraph{Step 1: (i) and (v) are equal.} The $\kappa$-gauge condition $\Gk\Theta=-\Theta$ is equivalent to $\Gamma_{11}\Theta=-\Gamma^{01}\Theta$. Multiplying by $C$ and transposing, this also gives 
\begin{equation}
	\label{s11} \Theta^TC\Gamma_{11}=-\Theta^TC\Gamma^{01} \,,
\end{equation}
where we used
\begin{equation}
	\label{s12} C^T=-C \quad,\quad \Gamma_{11}^T=\Gamma_{11} \quad,\quad (\Gamma^{01})^T=\Gamma^{01}\,,
\end{equation}
and that $C=\Gamma^0$ anticommutes with $\Gamma_{11}$ and with $\Gamma^{01}$. So, in a bilinear,
\begin{equation}\label{eq:G11rule}
	\Gamma_{11}\Theta=-\Gamma^{01}\Theta\,,\qquad \Theta\Gamma_{11}X=-\Theta\Gamma^{01}X\quad\text{for any matrix }X\,.
\end{equation}
In (v), 
\begin{equation}
	\label{s13} \Theta\Gamma_\alpha\Gamma_{11}E^{(3)}_\beta=-\Theta\Gamma_{11}\Gamma_\alpha E^{(3)}_\beta=\Theta\Gamma^{01}\Gamma_\alpha E^{(3)}_\beta\,.
\end{equation}
With $\Gamma^{01}\Gamma_0=-\Gamma_1$ and $\Gamma^{01}\Gamma_1=-\Gamma_0$, one finds
\begin{equation}
	\label{s14} \varepsilon^{\alpha\beta}\Gamma^{01}\Gamma_\alpha E^{(3)}_\beta=\Gamma_0E^{(3)}_0-\Gamma_1E^{(3)}_1=-\eta^{\alpha\beta}\Gamma_\alpha E^{(3)}_\beta\,,
\end{equation}
so that 
\begin{equation}
	\label{s15} \cL_{\rm(v)}=-T\eta^{\alpha\beta}\frac i4\Theta\Gamma_\alpha E^{(3)}_\beta=\cL_{\rm(i)}\,.
\end{equation}
Only the left spinor needs to be physical, so this holds for every term of $E^{(3)}$ separately. As a result, the total contribution of terms (i) and (v) is
\begin{equation}\label{eq:Liv}
	\cL_{\rm(i)}+\cL_{\rm(v)}=-\frac{iT}2\sum_{\beta=0,1}\Theta\Gamma^\beta E^{(3)}_\beta\,.
\end{equation} 

\paragraph{Step 2: $E^{(3)}$ at the tip and at threshold.} We substitute $\bS=3\Gt$, $\bT=\frac{3i}8\Gt$, $U_{ab}=u_{ab}\Gamma_a\Gamma_b$ (table~\ref{tab:U}, with $u_{ab}=u_{ba}$) and $\cD_\beta\Theta=\mathsf A_\beta\Theta$, where $\mathsf A_\beta=\frac38\Gamma^\beta\Gt$ for both $\beta=0,1$, in~\eqref{eq:E3}, and split $\sN=(\sM+\tilde\sM)+(\sN-\sM-\tilde\sM)$. This gives five groups of terms,
\begin{equation}
	\label{E3t} E^{(3)}_\beta=t_1+t_2+t_3+t_4+t_5\,,
\end{equation}
with
\begin{align}
	t_1={}&\tfrac16(\sM+\tilde\sM)\mathsf A_\beta\Theta\,,\nn\\
	t_2={}&\tfrac i{16}\,\Gt\Gamma^a\Theta\,\big(\Theta\Gamma_a\mathsf A_\beta\Theta\big)-\tfrac i{32}\,\Gamma^{ab}\Theta\,\big(\Theta\Gamma_a\Gt\Gamma_b\mathsf A_\beta\Theta\big)\,,\nn\\
	t_3={}&\tfrac1{32}(\sM+\tilde\sM)\Gt\Gamma_\beta\Theta\,,\qquad t_4=\tfrac1{32}\big[\Theta\Gamma_\beta(\sM+\tilde\sM)\Gt\big]C\,,\label{eq:E3threshold}\\
	t_5={}&\tfrac i{24}\,u_{ab}\Big[-\Gamma^{ab}\Theta\,(\Theta\Gamma_\beta\Gamma_a\Gamma_b\Theta)+\Gamma^{ab}\Gamma_{11}\Theta\,(\Theta\Gamma_\beta\Gamma_{11}\Gamma_a\Gamma_b\Theta)\nn\\
	&\hspace{1.4cm}-\tfrac12\Gamma_a\Gamma_b\Theta\,(\Theta\Gamma_\beta{}^{ab}\Theta)+\tfrac12\Gamma_{11}\Gamma_a\Gamma_b\Theta\,(\Theta\Gamma_\beta{}^{ab}\Gamma_{11}\Theta)\Big]\nn\\
	&+\tfrac i{24}\,u_{b\beta}\Big[\Gamma^{ab}\Theta\,(\Theta\Gamma_a\Gamma_b\Gamma_\beta\Theta)+\Gamma^{ab}\Gamma_{11}\Theta\,(\Theta\Gamma_a\Gamma_{11}\Gamma_b\Gamma_\beta\Theta)\Big]\,,\nn
\end{align}
with sums over $a\neq b$, and $\sM$ given by 
\begin{equation}
	\label{Mw} \sM w=\frac{3i}8\big[\frac12Y\,w+\Theta\,(\Theta\Gt w)+\Gamma^a\Gt\Theta\,(\Theta\Gamma_aw)\big]\,,
\end{equation} 
for any spinor $w$, and $\tilde\sM=\Gamma_{11}\sM\Gamma_{11}$. Four rules simplify the contraction of the groups $t_1,\dots,t_5$ with $\Theta\Gamma^\beta$:
\begin{itemize}
	\item[(R1)]\phantomsection\label{rule:R1} $\Gamma_{11}$ can be replaced by $-\Gamma^{01}$ next to $\Theta$, from either side, by~\eqref{eq:G11rule}.
	\item[(R2)]\phantomsection\label{rule:R2} $\Theta X\Theta$ vanishes unless $X$ contains an even number of transverse gamma matrices (otherwise $X$ maps one eigenspace of $\Gk$ to the other) and $CX$ is antisymmetric. The non-vanishing bilinears that occur are $Y=\Theta\Gt\Theta$ and
	\begin{equation}\label{eq:DPdef}
		D_{ab}\equiv\Theta\Gamma^0\Gamma^{ab}\Theta\,,\qquad P_{ab}\equiv\Theta\Gamma^1\Gamma^{ab}\Theta\qquad(a,b\ \text{transverse})\,,
	\end{equation}
	while $\Theta\Gamma^\alpha\Theta$, $\Theta\Gamma^{01}\Theta$, $\Theta\Gamma^{ab}\Theta$ and $\Theta\Gamma^{01}\Gt\Theta$ vanish.
	\item[(R3)]\phantomsection\label{rule:R3} $\Gt\Gamma^a=\varepsilon_a\Gamma^a\Gt$, with $\varepsilon_a=+1$ off $S^4$ and $-1$ on $S^4$, and $\Gt$ commutes with $\Gamma^{0}$, $\Gamma^1$ and $\Gamma_{11}$.
	\item[(R4)]\phantomsection\label{rule:R4}  Denoting by $\hat\beta$ the worldsheet index that pairs with $\beta$ (i.e. $\hat\beta=1$ for $\beta=0$, and $\hat\beta=0$ for $\beta=1$),  
	\begin{equation}
		\label{bbh} \Gamma^{01}\Gamma^\beta=\Gamma^{\hat\beta} \quad,\quad \Gamma_\beta\Gamma^{01}=\Gamma_{\hat\beta}\,.
	\end{equation}
\end{itemize}

\paragraph{Step 3: the monomials and their contractions.} Each term of~\eqref{eq:E3threshold} is a cubic monomial $X\Theta\,(\Theta Z\Theta)$ with constant matrices $X$, $Z$, and~\eqref{eq:Liv} turns it into the product of two bilinears $-\frac{iT}2(\Theta\Gamma^\beta X\Theta)(\Theta Z\Theta)$. We go through them in turn:
\begin{itemize}
	\item[$t_1$:] $\sM\mathsf A_\beta\Theta$ contains  
	\begin{equation}
		\label{t11} \frac12Y\mathsf A_\beta\Theta \quad,\quad \Theta(\Theta\Gt\mathsf A_\beta\Theta) \quad,\quad \Gamma^a\Gt\Theta(\Theta\Gamma_a\mathsf A_\beta\Theta)\,.
	\end{equation}
	After contraction with $\Theta\Gamma^\beta$ they give
	\begin{equation}
		\label{t12} \frac12Y(\Theta\Gamma^\beta\mathsf A_\beta\Theta)=\frac3{16}\eta^{\beta\beta}Y^2 \quad,\quad (\Theta\Gamma^\beta\Theta)(\Theta\Gt\mathsf A_\beta\Theta) =0 \,, 
	\end{equation}
	and, since by \rref{R2} only $a=\beta$ contributes in the last term,
	\begin{equation}
		\label{t13} (\Theta\Gamma^\beta\Gamma^\beta\Gt\Theta)(\Theta\Gamma_\beta\mathsf A_\beta\Theta)=\frac38\eta^{\beta\beta}Y^2\,.
	\end{equation}
	Both non-zero contributions in~\eqref{t12}-\eqref{t13} are proportional to $\eta^{\beta\beta}$ and cancel in the sum over $\beta$. By \rref{R1} and \rref{R4}, $\Theta\Gamma^\beta\tilde\sM\mathsf A_\beta\Theta=-\Theta\Gamma^{\hat\beta}\sM\mathsf A_{\hat\beta}\Theta$, with $\hat\beta$ the other worldsheet index, so the $\tilde\sM$ terms cancel in the same way. Hence 
	\begin{equation}
		\label{t14} t_1=0.
	\end{equation}
	\item[$t_2$:] In the first monomial only $a=\beta$ contributes, with $\Theta\Gamma_\beta\mathsf A_\beta\Theta=\frac38Y$. The contraction with $\Theta\Gamma^\beta$ is $\frac3{256}\eta^{\beta\beta}Y^2$, which again cancels in the sum over $\beta$. In the second monomial, $\Theta\Gamma^\beta\Gamma^{ab}\Theta$ requires $a,b$ transverse by \rref{R2}, and then \rref{R3} gives 
	\begin{equation}
		\label{t21} \Theta\Gamma_a\Gt\Gamma_b\mathsf A_\beta\Theta=\frac38\varepsilon_b\,\Theta\Gamma^\beta\Gamma^{ab}\Theta\,.
	\end{equation}
	The total $t_2$ after contraction with $\Theta\Gamma^\beta$ is thus
	\begin{equation}
		\label{t22} -\frac3{512}\varepsilon_b(\Theta\Gamma^\beta\Gamma^{ab}\Theta)^2\,,
	\end{equation}  
	i.e.\ $D_{ab}^2$ for $\beta=0$ and $P_{ab}^2$ for $\beta=1$ (defined in~\eqref{eq:DPdef}). Summing over ordered pairs,
	\begin{equation}\label{eq:t2hand}
		t_2=-\frac{3}{512}\sum_{a<b}(\varepsilon_a+\varepsilon_b)\big(D_{ab}^2+P_{ab}^2\big)\,.
	\end{equation}
	\item[$t_3$:] Contracting the $M$ term of $t_3$ in~\eqref{eq:E3threshold} with $\Theta \Gamma^\beta$ gives
	\begin{equation}
		\label{t31} \Theta\Gamma^\beta\sM\Gt\Gamma_\beta\Theta=\frac{3i}8\big[\frac12Y(\Theta\Gamma^\beta\Gt\Gamma_\beta\Theta)+0+(\Theta\Gamma^\beta\Gamma^a\Gt\Theta)(\Theta\Gamma_a\Gt\Gamma_\beta\Theta)\big] \,.
	\end{equation}
	The first bracket is $\frac12Y^2$, since $\Gamma^\beta\Gamma_\beta=1$ (no sum). In the last one only $a=\beta$ contributes, because $\Theta\Gamma^{01}\Gt\Theta=0$, and gives $Y^2$. Summing over $\beta$ gives $\frac{9i}8Y^2$. By \rref{R1} and \rref{R4} the $\tilde\sM$ term equals the $\sM$ term with $\beta\to\hat\beta$, so it doubles this. Hence 
	\begin{equation}
		\label{t32} t_3=-\frac i2\cdot\frac1{32}\cdot\frac{9i}4\,Y^2=\frac9{256}Y^2\,.
	\end{equation}
	\item[$t_4$:]  Let us define the row spinor 
	\begin{equation}
		\label{t41} r\equiv\Theta\Gamma_\beta(\sM+\tilde\sM)\Gt=\Theta^TC\Gamma_\beta(\sM+\tilde\sM)\Gt\,,
	\end{equation}
	with components $r_{\underline\gamma}$. They are cubic in $\Theta$, hence Grassmann-odd, and the components of the cubic monomial $t_4$ in~\eqref{eq:E3threshold} are\footnote{Note that this differs by a minus sign from the raised index spinor $r^{\underline\gamma}$, according to~\eqref{spbiInd}.}
	\begin{equation}
		\label{t42} t_4^{\underline\delta}=\frac1{32}\,r_{\underline\gamma}C_{\underline{\gamma\delta}}\,.
	\end{equation}
	Then
	\begin{align}
		\nn\Theta\Gamma^\beta t_4&=\frac1{32}\,\Theta^{\underline\alpha}(C\Gamma^\beta)_{\underline{\alpha\delta}}\,r_{\underline\gamma}C_{\underline{\gamma\delta}}\\
		\nn&=-\frac1{32}\,r_{\underline\gamma}C_{\underline{\gamma\delta}}(C\Gamma^\beta)_{\underline{\delta\alpha}}\Theta^{\underline\alpha}\\
		\nn&=-\frac1{32}\,r\,C\,C\Gamma^\beta\,\Theta\\
		\label{t4explicit}&=\frac1{32}\,\Theta\Gamma_\beta(\sM+\tilde\sM)\Gt\Gamma^\beta\Theta\,.
	\end{align}
	In the second step we moved $\Theta^{\underline\alpha}$ past the Grassmann-odd $r_{\underline\gamma}$, which gives the sign, and used that $C\Gamma^\beta$ is symmetric. In the last step we used $C^2=-1$. Since $\Gamma_\beta X\Gamma^\beta=\Gamma^\beta X\Gamma_\beta$ for any $X$ (no sum on $\beta$), this is the contraction $\Theta\Gamma^\beta t_3$ computed above, so 
	\begin{equation}
		\label{t4x} t_4=t_3=\frac9{256}Y^2\,.
	\end{equation}
	\item[$t_5$:] In the $u_{ab}$ bracket of $t_5$ in~\eqref{eq:E3threshold}, \rref{R2} restricts $a,b$ to transverse indices in all four monomials, since the contraction with $\Theta\Gamma^\beta$ produces $\Theta\Gamma^\beta\Gamma^{ab}\Theta$ or $\Theta\Gamma^\beta U_{ab}\Theta$.\footnote{Recall from table~\ref{tab:U}, $U_{ab} = u_{ab}\Gamma_{ab}$.} With \rref{R1} and \rref{R4} each monomial becomes $\pm u_{ab}D_{ab}^2$ or $\pm u_{ab}P_{ab}^2$. The four $u_{ab}$ contributions are proportional to $\sum_{a<b}u_{ab}(D_{ab}^2-P_{ab}^2)$, with coefficients
	\begin{equation}
		\label{t51} \frac1{24} \quad,\quad \frac1{24} \quad,\quad \frac1{48} \quad,\quad \frac1{48}\,.
	\end{equation}
	For instance, for the second monomial, 
	\begin{equation}
		\label{t52} \Theta\Gamma^\beta\Gamma^{ab}\Gamma_{11}\Theta=-\Theta\Gamma^\beta\Gamma^{01}\Gamma^{ab}\Theta\,,
	\end{equation}
	equals $P_{ab}$ for $\beta=0$ and $D_{ab}$ for $\beta=1$, while
	\begin{equation}
		\label{t53} \Theta\Gamma_\beta\Gamma_{11}U_{ab}\Theta=-u_{ab}\Theta\Gamma_\beta\Gamma^{01}\Gamma^{ab}\Theta\,,
	\end{equation}
	equals $-u_{ab}P_{ab}$ and $u_{ab}D_{ab}$. 
	
	In the $u_{b\beta}$ bracket, write $u_{b\beta}\equiv w_b$, with $w_b=\frac9{32}$, $-\frac9{32}$, $0$ for $b$ in the $(2,3)$, $(4,5)$ and $S^4$ directions. The two monomials then give
	\begin{equation}
		\label{t54} \pm\frac1{48}\sum_{a<b}(w_a+w_b)(D_{ab}^2-P_{ab}^2)\,,
	\end{equation}
	and cancel. Hence
	\begin{equation}\label{eq:t5hand}
		t_5=\Big(\frac1{24}+\frac1{24}+\frac1{48}+\frac1{48}\Big)\sum_{a<b}u_{ab}\big(D_{ab}^2-P_{ab}^2\big)=\frac18\sum_{a<b}u_{ab}\big(D_{ab}^2-P_{ab}^2\big)\,.
	\end{equation}
\end{itemize}
Altogether, substituting into~\eqref{eq:Liv},
\begin{equation}\label{eq:Livfinal}
	\cL_{\rm(i)}+\cL_{\rm(v)}=T\Big[\frac9{128}Y^2-\frac3{512}\sum_{a<b}(\varepsilon_a+\varepsilon_b)\big(D_{ab}^2+P_{ab}^2\big)+\frac18\sum_{a<b}u_{ab}\big(D_{ab}^2-P_{ab}^2\big)\Big]\,,
\end{equation}
with $a,b$ transverse. The channel dependence thus reduces to the $SO(8)$ structure of the transverse indices, through $\varepsilon_a$ and $u_{ab}$. These take the same value within each of the six classes $(23)$, $(ip)$, $(45)$, $(pI)$, $(iI)$ and $(IJ)$ of index pairs, with $i\in\{2,3\}$, $p\in\{4,5\}$ and $I,J\in\{6,\dots,9\}$. The analysis below will therefore naturally be organized according to these classes.  

\paragraph{Step 4: non-relativistic monomials.} We now substitute the non-relativistic expansion of $\Theta$ \eqref{eq:nr} into \eqref{eq:Livfinal}. The $Y^2$ term was already treated for the terms (ii),(iii),(iv) above, so we will focus on the new contributions $D_{ab}^2,P_{ab}^2$. Let us write $\Theta=(\theta_1,\theta_2)$ in the $\tau$ factor of~\eqref{Gexp}, with, from~\eqref{eq:nr} and~\eqref{eq:uA},   
\begin{equation}
	\label{th12} \theta_1=\frac1{2\sqrt T}\sum_A(\eta_A\psi_A+\eta_A^*\psib_A) \quad,\quad \theta_2=-\frac i{2\sqrt T}\sum_As_A(\eta_A\psi_A-\eta_A^*\psib_A)\,,
\end{equation}
Also recall that, from \eqref{Gexp}, $\Gamma^{ab}$ in \eqref{eq:DPdef} is given by
\begin{equation}
	\label{Gab} \Gamma^{ab}=1\otimes\gamma^{a-1\,b-1}\equiv1\otimes\hat\gamma^{ab}\,,
\end{equation}
for transverse $a,b$, with $\hat\gamma^{ab}$ real, antisymmetric and squaring to $-1$. Then using 
\begin{equation}
	\label{irC} C\Gamma^0=-1\otimes1  \quad,\quad C\Gamma^1=\tau_3\otimes1\,,
\end{equation}
into \eqref{eq:DPdef}, we obtain
\begin{equation}
	\label{DPnr} D_{ab}=-\big(\theta_1\hat\gamma^{ab}\theta_1+\theta_2\hat\gamma^{ab}\theta_2\big)\,,\qquad P_{ab}=\theta_1\hat\gamma^{ab}\theta_1-\theta_2\hat\gamma^{ab}\theta_2\,,
\end{equation}
with the notation $\theta\hat\gamma\theta\equiv\theta^T\hat\gamma\theta$. 

Introducing the one-particle matrices
\begin{equation}
	\label{eq:defMK} M^{ab}_{AB}=\eta_A^\dagger\hat\gamma^{ab}\eta_B\,,\qquad K^{ab}_{AB}=\eta_A^T\hat\gamma^{ab}\eta_B\,,
\end{equation}
and substituting \eqref{th12} into \eqref{DPnr}, the $\theta$ bilinears in \eqref{DPnr} can be expressed as\footnote{We use the antisymmetric nature of $\hat{\gamma}$ to express both $\bar\psi\psi$ terms in terms of $M_{AB}$.}
\begin{align}
	\nn\theta_1\hat\gamma\theta_1&=\tfrac1{4T}\sum_{AB}\Big[K_{AB}\psi_A\psi_B+2M_{AB}\,\psib_A\psi_B+K^*_{AB}\,\psib_A\psib_B\Big]\,,\\
	\label{thMK}\theta_2\hat\gamma\theta_2&=-\tfrac1{4T}\sum_{AB}s_As_B\Big[K_{AB}\psi_A\psi_B-2M_{AB}\,\psib_A\psi_B+K^*_{AB}\,\psib_A\psib_B\Big]\,,
\end{align}
where we dropped the label $ab$.
Note that $M^{ab}$ in \eqref{eq:defMK} corresponds to the action of the rotation generator $\hat\gamma^{ab}$ on the one-particle states, while $K^{ab}$ pairs a particle with the antiparticle of another. 

It will be useful in the following to note that the entries of $M$ and $K$ in \eqref{eq:defMK} are non-zero only for $s_As_B=\varepsilon_a\varepsilon_b$. Indeed, from~\eqref{otherG}, $\Gt=1\otimes\gamma^{5678}$ with $\gamma^{5678}$ real and symmetric, which acts on the eigenvectors $\eta_A$ as in \eqref{eq:chiralities}-\eqref{eq:s}, \begin{equation}
	\label{Gteta} \gamma^{5678}\eta_A=s_A\eta_A \,. 
\end{equation}
By \rref{R3}, we also have 
\begin{equation}
	\label{ires1} \hat\gamma^{ab}\gamma^{5678}=\varepsilon_a\varepsilon_b\,\gamma^{5678}\hat\gamma^{ab} \,.
\end{equation}
From \eqref{Gteta} and \eqref{ires1}, $\eta_A^T\hat\gamma^{ab}\gamma^{5678}\eta_B$ can then be evaluated in two ways, which gives 
\begin{equation}
	\label{ires2} s_B\,K^{ab}_{AB}=\varepsilon_a\varepsilon_b\,s_A\,K^{ab}_{AB} \,,
\end{equation}
so that $K^{ab}_{AB}=0$ unless $s_As_B=\varepsilon_a\varepsilon_b$, and likewise for $M^{ab}$. 

The result that we just showed implies in particular that $s_As_B$ can be replaced by $\varepsilon_a\varepsilon_b$ in \eqref{thMK}. Substituting into \eqref{DPnr}, we find:
\begin{itemize}
	\item if $\varepsilon_a\varepsilon_b=+1$ (both indices off $S^4$ or both on it): $D_{ab}=-\frac1T\sum_{AB}M^{ab}_{AB}\psib_A\psi_B$ is a density and $P_{ab}=\frac1{2T}\sum_{AB}\big(K^{ab}_{AB}\psi_A\psi_B+K^{ab*}_{AB}\psib_A\psib_B\big)$ a pair operator;
	\item if $\varepsilon_a\varepsilon_b=-1$ (one index off $S^4$ and one on it): $D_{ab}=-\frac1{2T}\sum_{AB}\big(K^{ab}_{AB}\psi_A\psi_B+K^{ab*}_{AB}\psib_A\psib_B\big)$ is a pair operator and $P_{ab}=\frac1T\sum_{AB}M^{ab}_{AB}\psib_A\psi_B$ a density;
\end{itemize}
The Grassmann monomials in~\eqref{eq:Livfinal} that conserve particle number are therefore of three types only: $(\psib_A\psi_A)(\psib_B\psi_B)$ from $Y^2$; $M^{ab}_{AB}M^{ab}_{CD}\,\psib_A\psi_B\psib_C\psi_D$ from the square of a density; and $\frac{1}{2}K^{ab}_{AB}K^{ab*}_{CD}\,\psi_A\psi_B\psib_C\psib_D$ from the square of a pair operator.

\paragraph{Step 5: the vertices.} We will now map each type of Grassmann monomial to a Fock space operator via normal ordering~\eqref{eq:fock} and read off its eigenvalue on the two-fermion states. The $Y^2$ monomial was already treated in~\eqref{eq:Y}, so we now focus on the density and pair terms:
\begin{itemize}
	\item The square of a density maps to the normal-ordered square, 
	\begin{equation}
		\label{Mfock} \big(\sum_{AB} M_{AB}\psib_A\psi_B\big)^2\longmapsto \sum_{AB}\sum_{CD} M_{AB}M_{CD}\psi_A^\dagger\psi_C^\dagger\psi_D\psi_B \,,
	\end{equation}
	which acts on the internal wavefunction $\chi_{AB}$ of  two-particle (s-wave) states as  
	\begin{equation}
		\label{mapchiM} \chi \mapsto 2M\chi M^T \, .
	\end{equation}
	On the state itself, this action is equivalent to
	\begin{equation}
		\label{mapstate} |A,B\rangle \mapsto 2(M\otimes M)|A,B\rangle\,,\qquad M|A\rangle \equiv \sum_C M_{CA}|C\rangle \,,   
	\end{equation} 
	which is convenient to write as
	\begin{equation}
		\label{mapstate2} |A,B\rangle \mapsto 2M_1M_2|A,B\rangle\,,
	\end{equation}
	with $M_1$ acting on the first particle of the state, and $M_2$ on the second particle. 
	
	Now recall that
	$M^{ab}$ in our case is~\eqref{eq:defMK}, the matrix of the $SO(8)$ rotation generator $\hat\gamma^{ab}$ on the eight one-particle states. A single $M^{ab}_1M^{ab}_2$ does not commute with the symmetries, and therefore mixes the channels. The sum over all generators of a subalgebra $\mathfrak g$ of $so(8)$, however, can be written in terms of Casimir operators. Denoting  
	\begin{equation}
		\label{gH} \hat\gamma^{ab}_i=-2i\Sigma_i^{ab}\,,\quad i\in\{1,2\}\,,
	\end{equation}
	where the $\Sigma^{ab}_i$ are Hermitian, and introducing the generators of the $SO(8)$ action on the pair 
	\begin{equation}
		\label{gH2} \Sigma^{ab}=\Sigma^{ab}_1+\Sigma^{ab}_2\,,
	\end{equation}
	the sum over a given subalgebra $\mathfrak g$ may be expressed as
	\begin{equation}\label{eq:casimirtrick}
		\sum_{(ab)\in\mathfrak g}M^{ab}_1M^{ab}_2=-4\sum_{(ab)\in\mathfrak g}\Sigma^{ab}_1\Sigma^{ab}_2=-2\big(C_{\mathfrak g}-C_{\mathfrak g,1}-C_{\mathfrak g,2}\big)\,,
	\end{equation}
	where 
	\begin{equation}
		\label{Cg} C_{\mathfrak g}=\sum_{(ab)\in\mathfrak g}(\Sigma^{ab})^2 \quad,\quad C_{\mathfrak g,i}=\sum_{(ab)\in\mathfrak g}(\Sigma_i^{ab})^2
	\end{equation}
	are respectively the quadratic Casimir operator of $\mathfrak g$ on the pair, and on the particle $i$. For $\mathfrak g=so(k)$, the rotations of $k$ of the transverse directions, each $(\Sigma^{ab}_i)^2=-\frac14(\hat\gamma^{ab})^2=\frac14$, so 
	\begin{equation}
		\label{Cgik} C_{\mathfrak g,i}=\frac14\cdot\frac{k(k-1)}2=\frac{k(k-1)}8\,,
	\end{equation} 
	is a number. As for the pair Casimir $C_{\mathfrak g}$, it commutes with the generators $\Sigma^{ab}$, and also with the reflections $P_\perp$ and $R$, which change the sign of some generators but leave the sum of their squares invariant. $C_{\mathfrak g}$ therefore commutes with $J$, $n$, $SO(4)$, $P_\perp$ and $R$. Under the group generated by these symmetries, each channel of table~\ref{tab:channels} is irreducible and no two channels are equivalent\footnote{$P_\perp$ and $R$ relate the opposite values of $J$ and $n$ within a channel. $R$ also exchanges the two $SU(2)$ triplets of the adjoint, and separates $B$ from $B'$.}. By Schur's lemma, $C_{\mathfrak g}$ therefore acts on each channel as a number, given in  table~\ref{tab:casimirs}, and so does the left-hand side of~\eqref{eq:casimirtrick}. 
	
	For instance, for the $so(4)$ of the directions $6,\dots,9$, $\sum M_1M_2=-2(C_4-3)$. For $\cL^M_{(IJ)}=T\sum_{(IJ)}D_{IJ}^2$, this gives $-\frac{16}9x(C_4-3)$, i.e.\ $\frac{16}3x$ on $B$, $B'$ and $(aa,bb)$, $-\frac{16}9x$ on the adjoint and $0$ on the $ab$ and $a\bar b$ channels, which is a row of table~\ref{tab:classes}. Classes of indices $(ab)$ that are not subalgebras are obtained by subtraction. For instance, $(ip)$ together with $(23)$ and $(45)$ forms the $so(4)'$ of the directions $2,\dots,5$, so that $\sum_{(ip)}M_1M_2=\sum_{so(4)'}M_1M_2-M^{23}_1M^{23}_2-M^{45}_1M^{45}_2$.
	
	\item The square of a pair operator maps to 
	\begin{equation}
		\label{pairs} \Big(\frac{1}{2}\sum_{AB} \big(K_{AB}\psi_A\psi_B+K^*_{AB}\psib_A\psib_B\big)\Big)^2 \mapsto  -\frac1{2}\Pi_K^\dagger\Pi_K \quad,\quad \Pi_K=\sum_{AB} K_{AB}\psi_A\psi_B\,,
	\end{equation}
	which is proportional to the projector onto the single pair state $\Pi_K^\dagger|0\rangle$. These states are orthogonal, as can be seen by computing their overlap
	\begin{equation}
		\label{pairs2} \langle 0|\Pi_{K^{ab}}\Pi_{K^{cd}}^\dagger|0\rangle= 2\sum_{AB}K^{ab}_{AB}K^{cd*}_{AB}=-2\tr\big(P\hat\gamma^{ab}P\hat\gamma^{cd}\big)\,,
	\end{equation}
	with $P$ the projector onto the eight physical spinors $\eta_A$   
	\begin{equation}
		\label{pairs3} P=\sum_B\eta_B\eta_B^\dagger=\frac12(1-\gamma_9) = \sum_A\eta_A^*\eta_A^T\,,
	\end{equation}
	where the last equality is obtained from the fact that $\eta_A^*=\eta_{\bar A}$ span the same eight vectors as $\eta_A$. Since $\hat\gamma^{ab}$ commutes with $\gamma_9$, it also commutes with $P$ in \eqref{pairs3}, so that the overlap between pair states in~\eqref{pairs2} can be written as
	\begin{equation}
		\label{pairs4} \langle 0|\Pi_{K^{ab}}\Pi_{K^{cd}}^\dagger|0\rangle= -2\tr\big(P\hat\gamma^{ab}\hat\gamma^{cd}\big)=16\,\delta^{ab,cd}\,.
	\end{equation}
	To write the last equality we used that, on the one hand, $(\hat\gamma^{ab})^2=-1$ (and $\tr P=8$), and on the other hand, for $(ab)\neq(cd)$, $\hat\gamma^{ab}\hat\gamma^{cd}$ and $\gamma_9\hat\gamma^{ab}\hat\gamma^{cd}$ are products of two, four or six distinct $\gamma^k$, which are traceless. 
	
	The sum of \eqref{pairs} over a given class of indices $(ab)$ therefore acts as $-8$ times the projector onto the span of the pair states of the class. Since $\Pi_K^\dagger$ transforms under the symmetries like the generator $\hat\gamma^{ab}$, this span carries definite quantum numbers, and it is exactly one channel: $(23)$ gives $B$, $(45)$ gives $B'$, $(IJ)$ the adjoint, $(ip)$ the four states $aa$, $\bar a\bar a$, $bb$, $\bar b\bar b$ ($J=\pm1$, $n=\pm1$), $(iI)$ the eight $ab$ states ($J=\pm1$, vector of $SO(4)$) and $(pI)$ the eight $a\bar b$ states ($n=\pm1$, vector of $SO(4)$).

	As a result, a pair squared contribution to the (i)-(v) Lagrangian~\eqref{eq:Livfinal}, of the form 
	\begin{equation}
		\label{pairs5} \cL^K_{\rm class}=c\,T\sum_{(ab)\in\rm class}\Big(\frac1{2T}\sum_{AB}\big(K_{AB}^{ab}\psi_A\psi_B+K^{ab*}_{AB}\psib_A\psib_B\big)\Big)^2\,,
	\end{equation} 
	maps to $-\frac{8c}T$ times the projector onto that span, i.e.\ to $-\frac{32}9c$ in units of $x$.

\end{itemize}

For the contribution of the densities squared we need a certain number of Casimirs for each class of index pairs. Denoting 
\begin{equation}
	\label{Lab} \cL^M_{\text{class}} = T\sum_{(ab)\in \text{class}}\Big(\frac{1}{T}\sum_{AB} M^{ab}_{AB}\psib_A\psi_B\Big)^2 = \frac{4}{9}x\sum_{(ab)\in \text{class}}\Big(\sum_{AB} M^{ab}_{AB}\psib_A\psi_B\Big)^2\,,
\end{equation}
and using~\eqref{mapstate2} and~\eqref{eq:casimirtrick}, we have:
\begin{itemize}
	\item $(23)$ and $(45)$ are the generators of $J$ and $n$. In other words, $\hat\gamma^{23}=-2iJ$, which from \eqref{mapstate2} gives $\cL^M_{(23)}=-\frac{32}9x\,J_1J_2$, and similarly $\cL^M_{(45)}=-\frac{32}9x\,n_1n_2$;
	\item As explained above, $(IJ)$ generates $so(4)=su(2)\oplus su(2)$, which gives $\cL^M_{(IJ)}=-\frac{16}9x(C_4-3)$;
	\item $(ip)$ completes $(23)$ and $(45)$ to the $so(4)'$ of the directions $2,3,4,5$, under which $(a,\bar a)$ and $(b,\bar b)$ are doublets of the two $su(2)$ factors, so: $\cL^M_{(ip)}=-\frac{16}9x(C_4'-3)+\frac{32}9x(J_1J_2+n_1n_2)$;
	\item $(iI)$ completes $(23)$ and $(IJ)$ to the $so(6)$ of the directions $2,3,6,\dots,9$, under which $(a,\bar b)$ form a $\mathbf4$ and $(\bar a,b)$ a $\bar{\mathbf 4}$: $\cL^M_{(iI)}=-\frac{16}9x(C_6-\frac{15}2)+\frac{32}9xJ_1J_2+\frac{16}9x(C_4-3)$.
	\item $(pI)$ completes $(45)$ and $(IJ)$ to the $so(6)'$ of the directions $4,5,6,\dots,9$, under which $(a, b)$ form a $\mathbf4$: $\cL^M_{(pI)}=-\frac{16}9x(C_6'-\frac{15}2)+\frac{32}9x\,n_1n_2+\frac{16}9x(C_4-3)$.
\end{itemize}

Here we label the irreducible representations of $so(6)\simeq su(4)$ by their dimensions: $\mathbf4$ and $\bar{\mathbf4}$ are the two Weyl spinors of $so(6)$, i.e.\ the fundamental and antifundamental representations of $su(4)$, $\mathbf6$ is the vector, i.e.\ the antisymmetric part of $\mathbf4\otimes\mathbf4$, $\mathbf{15}$ is the adjoint and $\mathbf1$ the singlet. The eight one-particle states form $\mathbf4\oplus\bar{\mathbf4}$, so that the 28 antisymmetric two-fermion states decompose as $\Lambda^2\mathbf4\oplus(\mathbf4\otimes\bar{\mathbf4})\oplus\Lambda^2\bar{\mathbf4}=\mathbf6\oplus(\mathbf1\oplus\mathbf{15})\oplus\mathbf6$. In the normalisation $C=\sum(\Sigma^{ab})^2$, $C=\frac{15}4$ on $\mathbf4$ and $\bar{\mathbf4}$, and $C=0$, $5$ and $8$ on the $\mathbf1$, $\mathbf6$ and $\mathbf{15}$ of $so(6)$. The quantum numbers of the different two-fermion channels are summarized in table~\ref{tab:casimirs}.
\begin{table}[h]
	\centering\small
	\begin{tabular}{lccccccc}
		\toprule
		& $J_1J_2$ & $n_1n_2$ & $C_4$ & $C_4'$ & $C_6$ & $C'_6$ \\
		\midrule
		$B$ & $-\frac14$ & $-\frac14$ & $0$ & $4$ & $8$ & $0$\\
		$B'$ & $-\frac14$ & $-\frac14$ & $0$ & $4$ & $0$ & $8$\\
		adjoint & $-\frac14$ & $-\frac14$ & $4$ & $0$ & $8$ & $8$\\
		$ab$ & $\frac14$ & $-\frac14$ & $3$ & $3$ & $8$ & $5$\\
		$aa$, $bb$ & $\frac14$ & $\frac14$ & $0$ & $4$ & $5$ & $5$\\
		$a\bar b$ & $-\frac14$ & $\frac14$ & $3$ & $3$ & $5$ & $8$\\
		\bottomrule
	\end{tabular}
	\caption{Eigenvalues, in each two-fermion channel, of $J_1J_2$, $n_1n_2$, and of the quadratic Casimir operators~\eqref{Cg} of the subalgebras $so(4)$, $so(4)'$, $so(6)$ and $so(6)'$, which rotate the transverse directions $6,\dots,9$; $2,\dots,5$; $2,3,6,\dots,9$; and $4,\dots,9$, respectively.}
	\label{tab:casimirs}
\end{table}
$C_4'=4$ for $B$ and $B'$ because their $a\bar a$ and $b\bar b$ components are $SO(4)$ singlets, hence symmetric in the $so(4)'$ labels, i.e.\ in the triplet of the relevant $su(2)$, while the adjoint is in the singlet. $B'$ is the $so(6)$ singlet in $\mathbf4\otimes\bar{\mathbf4}$, because its pair operator $P_{45}$ commutes with $so(6)$, and $B$ is the $so(6)'$ singlet. The resulting class sums are given in table~\ref{tab:classes}.

\begin{table}[h]
	\centering\small
	\setlength{\tabcolsep}{4pt}
	\begin{tabular}{lcccccccc}
		\toprule
		class & $\varepsilon_a\varepsilon_b$ & & $B$ & $B'$ & adjoint & $ab$ & $aa$, $bb$ & $a\bar b$\\
		\midrule
		$(23)$ & $+$ & $\sum D^2$ (density) & $\frac89$ & $\frac89$ & $\frac89$ & $-\frac89$ & $-\frac89$ & $\frac89$ \\
		& & $\sum P^2$ (pair) & $-\frac{32}9$ & $0$ & $0$ & $0$ & $0$ & $0$\\
		$(ip)$ & $+$ & $\sum D^2$ (density) & $-\frac{32}9$ & $-\frac{32}9$ & $\frac{32}9$ & $0$ & $0$ & $0$\\
		& & $\sum P^2$ (pair) & $0$ & $0$ & $0$ & $0$ & $-\frac{32}9$ & $0$\\
		$(45)$ & $+$ & $\sum D^2$ (density) & $\frac89$ & $\frac89$ & $\frac89$ & $\frac89$ & $-\frac89$ & $-\frac89$ \\
		& & $\sum P^2$ (pair) & $0$ & $-\frac{32}9$ & $0$ & $0$ & $0$ & $0$\\
		$(pI)$ & $-$ & $\sum D^2$ (pair) & $0$ & $0$ & $0$ & $0$ & $0$ & $-\frac{32}9$ \\
		& & $\sum P^2$ (density) & $\frac{64}9$ & $-\frac{64}9$ & $0$ & $\frac{32}9$ & $0$ & $0$\\
		$(iI)$ & $-$ & $\sum D^2$ (pair) & $0$ & $0$ & $0$ & $-\frac{32}9$ & $0$ & $0$\\
		& & $\sum P^2$ (density) & $-\frac{64}9$ & $\frac{64}9$ & $0$ & $0$ & $0$ & $\frac{32}9$ \\
		$(IJ)$ & $+$ & $\sum D^2$ (density) & $\frac{16}3$ & $\frac{16}3$ & $-\frac{16}9$ & $0$ & $\frac{16}3$ & $0$\\
		& & $\sum P^2$ (pair) & $0$ & $0$ & $-\frac{32}9$ & $0$ & $0$ & $0$\\
		\bottomrule
	\end{tabular}
	\caption{Eigenvalue of the operator to which the term $\cL=T\sum_{(a,b)\in\text{class}}D_{ab}^2$ or $T\sum P_{ab}^2$ maps, for each class of indices, and in each two-fermion channel, in units of $x$. In each channel the corresponding operator is a multiple of the identity. The term $\cL=TY^2$ gives $-\frac89$ in every channel.  The density/pair labels refer to the classification of Step~4.}
	\label{tab:classes}
\end{table}
With $\varepsilon_a+\varepsilon_b=2,2,2,0,0,-2$ and $u_{ab}=\frac9{32},-\frac9{32},\frac{33}{32},-\frac3{16},0,\frac7{32}$ for the classes in the order of table~\ref{tab:classes}, \eqref{eq:Livfinal} and table~\ref{tab:classes} finally give the entries of table~\ref{tab:E3pieces} for the contribution of terms (i) and (v) of~\eqref{tabterms}. For instance, in the axion channel,
\begin{gather*}
	t_2=-\tfrac3{256}\Big[\big(\tfrac89-\tfrac{32}9\big)-\tfrac{32}9+\tfrac89-\tfrac{16}3\Big]=\tfrac18\,,\qquad t_3+t_4=\tfrac9{128}\cdot\big(-\tfrac89\big)=-\tfrac1{16}\,,\\
	t_5=\tfrac18\Big[\tfrac9{32}\big(\tfrac89+\tfrac{32}9\big)+\tfrac9{32}\cdot\tfrac{32}9+\tfrac{33}{32}\cdot\tfrac89+\tfrac3{16}\cdot\tfrac{64}9+\tfrac7{32}\cdot\tfrac{16}3\Big]=\tfrac{17}{24}\,,
\end{gather*}
so that $\cL_{\rm(i)}+\cL_{\rm(v)}$  gives $\frac18-\frac1{16}+\frac{17}{24}=\frac{37}{48}$, as in table~\ref{tab:E3pieces}. With $\mathcal H=-\cL$, this gives the contribution $-\frac{37}{96}$ of each of the terms (i) and (v) to the vertex in table~\ref{tab:pieces}.
\begin{table}[h]
	\centering\small
	\begin{tabular}{lcccccc}
		\toprule
		term of $E^{(3)}$ & axion, $B'$ & adjoint & $ab$ ($J=\pm1)$ & $aa$, $bb$ & $a\bar b$\\
		\midrule
		$t_1$: $\frac16(\sM+\tilde\sM)\cD\Theta$ & $0$ & $0$ & $0$ & $0$ & $0$\\
		$t_2$: $\frac16(\sN-\sM-\tilde\sM)\cD\Theta$ \ ($\bS$ terms of $\sN$) & $1/8$ & $-1/8$ & $0$ & $1/8$ & $0$\\
		$t_3$: $\frac1{96}(\sM+\tilde\sM)\bS\Gamma_\beta\Theta$ & $-1/32$ & $-1/32$ & $-1/32$ & $-1/32$ & $-1/32$ \\
		$t_4$: $\frac1{96}\Theta\Gamma_\beta(\sM+\tilde\sM)\tilde\bS C$ & $-1/32$ & $-1/32$ & $-1/32$ & $-1/32$ & $-1/32$ \\
		$t_5$: $U_{ab}$ terms & $17/24$ & $5/72$ & $1/6$ & $-1/8$ & $0$\\
		\midrule
		total, (i)+(v) & $37/48$ & $-17/144$ & $5/48$ & $-1/16$ & $-1/16$ \\
		\bottomrule
	\end{tabular}
	\caption{Decomposition of the $E^{(3)}$-dependent part of the interaction Lagrangian, as eigenvalues of the corresponding operators, in units of $x$. The different contributions are defined in~\eqref{eq:E3threshold}.}
	\label{tab:E3pieces}
\end{table}

\paragraph{Final vertex results.}
Table~\ref{tab:pieces} gives the contribution of each term (i)-(v) to the vertex $v$ in~\eqref{eq:Hrel} for each channel, in units of $x$, obtained from~\eqref{v1} and table~\ref{tab:E3pieces} with $\mathcal H=-\cL$.
\begin{table}[h]
	\centering\small
	\begin{tabular}{lcccc}
		\toprule
		term & $(a\bar a)_1$: axion & $a\bar a$ adjoint & $ab$ ($J=\pm1$) & $aa,bb,a\bar{b}\, (n=\pm1)$\\
		\midrule
		(i) NG, $e\cdot E^{(4)}$ & $-37/96$ & $17/288$ & $-5/96$ & $1/32$\\
		(ii) NG, $E^{(2)}\cdot E^{(2)}$ & $1/32$ & $1/32$ & $1/32$ & $1/32$\\
		(iii) NG, elimination of $h_{\alpha\beta}$ & $-1/16$ & $-1/16$ & $-1/16$ & $-1/16$\\
		(iv) WZ, $\Theta\Gamma\cD\Theta\,\Theta\Gamma\Gamma_{11}\cD\Theta$ & $-1/32$ & $-1/32$ & $-1/32$ & $-1/32$\\
		(v) WZ, $e\cdot\Theta\Gamma\Gamma_{11}E^{(3)}$ & $-37/96$ & $17/288$ & $-5/96$ & $1/32$\\
		boson exchange & $0$ & $0$ & $0$ & $0$\\
		\midrule
		total $v/x$ & $-5/6$ & $1/18$ & $-1/6$ & $0$\\
		\bottomrule
	\end{tabular}
	\caption{Contributions of the five order-$\Theta^4$ terms to the threshold interaction $v$, for each two-fermion channel and in units of $x=\MKK^2/\sigma_s$.}
	\label{tab:pieces}
\end{table}

Note that the channel-independent contributions to the vertex, $-\frac1{16}$ from (ii)--(iv) and $+\frac1{16}$ from  $t_3$+$t_4$, cancel. The interaction vertices therefore come entirely from the $\bS$ terms of $\sN$ ($t_2$) and from $U_{ab}$ ($t_5$), with the latter giving the largest contribution. 

\subsection{Direct numerical evaluation}

Since the above analytic calculation is technically involved (especially the $E^{(3)}$ terms), we point out that the most straightforward way to extract the contact vertices from the quartic Lagrangian~\eqref{tabterms} is via a numerical method. This provides an alternative rigorous algorithmic approach that can be applied to any quartic Lagrangian, however complicated. The method can be decomposed into four steps.

\emph{(1) Grassmann algebra.} We represent Grassmann numbers as polynomials in the 16 generators $\psi_A$, $\psib_A$, stored as lists of monomials with their coefficients. The product of two monomials is brought to a fixed ordering of the generators, with the corresponding sign. We chose the ordering as first $\psi_A$, then $\psib_A$, with the species in the order $a_1,a_2,\bar a_1,\bar a_2,b_1,b_2,\bar b_1,\bar b_2$ in each block. A monomial is then stored as a set of distinct generators, i.e.\ as their product in this order. The product of two monomials is zero if they share a generator, and otherwise equals the sign of the permutation that sorts the concatenated generators, times the monomial of their union.

\emph{(2) Inputs.} The spinor $\Theta$ of~\eqref{eq:nr} is a 32-component vector of polynomials of degree one, whose coefficients are the polarisations $u_A$, $\bar u_A$ of~\eqref{eq:uA}. These are built from explicit real symmetric $16\times16$ matrices $\gamma^k$, which can be constructed as tensor products of Pauli matrices. Specifically, with $\epsilon\equiv i\tau_2$, we may use
\begin{equation}\label{eq:gamma8}
	\begin{gathered}
		\gamma^1=1\otimes1\otimes1\otimes\tau_1\,,\quad \gamma^2=1\otimes1\otimes1\otimes\tau_3\,,\quad \gamma^3=1\otimes1\otimes\epsilon\otimes\epsilon\,,\quad \gamma^4=1\otimes\epsilon\otimes\tau_1\otimes\epsilon\,,\\
		\gamma^5=\tau_1\otimes\epsilon\otimes\tau_3\otimes\epsilon\,,\quad \gamma^6=\tau_3\otimes\epsilon\otimes\tau_3\otimes\epsilon\,,\quad \gamma^7=\epsilon\otimes1\otimes\tau_3\otimes\epsilon\,,\quad \gamma^8=\epsilon\otimes\tau_1\otimes\tau_1\otimes\epsilon\,.
	\end{gathered}
\end{equation}
In this basis $\gamma_9=\gamma^1\cdots\gamma^8=-\epsilon\otimes\tau_3\otimes\tau_1\otimes\epsilon$, and the spinors $\eta_A$ of~\eqref{eq:etaA} are the joint eigenvectors defined with these matrices. The other inputs are the $32\times32$ matrices $\Gamma^a$, $C$ and $\Gamma_{11}$ of~\eqref{Gexp}, the tip values~\eqref{eq:STU} of $\bS$, $\bT$ and $U_{ab}$, and the threshold rule~\eqref{F0}. Steps 1--5 above, and in particular the matrices $M^{ab}$ and $K^{ab}$, are not used.

\emph{(3) The five terms.} With these matrices we compute all the ingredients of~\eqref{tabterms}: the bilinears $\Theta X\Theta=\sum_{\underline{ij}}\Theta^{\underline i}(CX)_{\underline{ij}}\Theta^{\underline j}$, the matrices $\sM$, $\tilde\sM$ and $\sN$ acting on spinors, $E^{(2)}$, and $E^{(3)}_\beta$ from~\eqref{eq:E3}, with all indices $a,b\in\{0,\dots,9\}$. Each term is then a polynomial of degree four in the generators, of which we keep the monomials with two $\psi$'s and two $\psib$'s. Abstractly, writing a term as $q_{\underline{ijkl}}\Theta^{\underline i}\Theta^{\underline j}\Theta^{\underline k}\Theta^{\underline l}$ with totally antisymmetric $q$, these monomials are
\begin{equation}\label{eq:quartic-NR}
	6\,q_{\underline{ijkl}}\;\bar u_C^{\underline i}\bar u_D^{\underline j}u_A^{\underline k}u_B^{\underline l}\;\psib_C\psib_D\psi_A\psi_B\,,
\end{equation}
where $6=\binom42$ counts the choices of the two $\Theta$'s that provide the $\psib$'s. With~\eqref{eq:fock} and $\mathcal H=-\cL$, this gives $\mathcal W_{CD,AB}=12\,q_{\underline{ijkl}}\,\bar u_C^{\underline i}\bar u_D^{\underline j}u_A^{\underline k}u_B^{\underline l}$ in~\eqref{eq:Hint}.

\emph{(4) Contact matrix and channels.} In practice we read off $W$ directly from the coefficients. The 28 states $|AB\rangle=\psi^\dagger_A\psi^\dagger_B|0\rangle$, $A<B$, form an orthonormal basis of the s-wave internal states. A monomial $h\,\psi_A\psi_B\psib_C\psib_D$ of $\cL$, with $A<B$ and $C<D$, maps by~\eqref{eq:fock} to $h\,\psi^\dagger_C\psi^\dagger_D\psi_A\psi_B$, which sends $|AB\rangle$ to $-h\,|CD\rangle$. With $\mathcal H=-\cL$, it therefore contributes $h$ to $\langle CD|W|AB\rangle$.

To identify the channels, we build in the same basis the $28\times28$ matrices of $J$, $n$, the $SO(4)$ Casimir $C_4$ and $R$, from their one-particle matrices $2T\,u_B^\dagger\,\mathcal O\,u_A$ as in~\eqref{d1}. The matrices $J^2$, $n^2$, $C_4$ and $R$ commute with each other. We diagonalise $J^2+\alpha\,n^2+\beta\,C_4$, with generic coefficients $\alpha$ and $\beta$, so that its eigenvalue separates the different values of $(J^2,n^2,C_4)$ in table~\ref{tab:channels}. Grouping its orthonormal eigenvectors $v$ by eigenvalue gives the projectors $\sum_vvv^\dagger$ onto the channels, and the projector onto the $J=n=C_4=0$ states is split into $B$ and $B'$ by $\frac12(1\pm R)$. We then check that $W$ is a multiple of the identity on each channel, and has no matrix elements between different channels.


\section{Bound states in one dimension}\label{app:boundstates}

In one spatial dimension any attractive short-range potential, with 
\begin{equation}
\label{1d1} \int V\,d\sigma=-g<0 \,,
\end{equation}
has a bound state in the even channel~\cite{Simon:1976un}. For small $\epsilon$, the trial function 
\begin{equation}
\label{1d2} \Psi_\epsilon(\sigma)\equiv \sqrt\epsilon\,e^{-\epsilon|\sigma|}
\end{equation}
has kinetic energy $\epsilon^2/(2\mu)$, with $\mu$ the reduced mass, and potential energy $-\epsilon g+O(\epsilon^2)$:
\begin{equation}\label{eq:variational}
E(\epsilon)=\frac{\epsilon^2}{2\mu}+\epsilon\int d\sigma\,V(\sigma)\,e^{-2\epsilon|\sigma|}=\frac{\epsilon^2}{2\mu}-g\,\epsilon+\cO(\epsilon^2)\,,
\end{equation}
where the $\cO(\epsilon^2)$ term is controlled by the range of $V$. The energy \eqref{eq:variational} is negative for small $\epsilon$, and by the variational principle so is the ground-state energy. An odd wavefunction vanishes at the origin, so it does not feel a $\delta$-function, and it binds only for strong enough attraction, like an s-wave in three dimensions. 

The difference between dimensions can be traced to the density of states at low energy. To see this, consider a contact interaction in $d$ spatial dimensions 
\begin{equation}
\label{1d3}V_d(\vec x) = -g\,\delta^{(d)}(\vec x)\,.
\end{equation}
In momentum space, the Schr\"odinger equation for a bound state of energy $-E_B$ reads
\begin{equation}
\label{1d4} \left(\frac{p^2}{2\mu}+E_B\right)\tilde\Psi(p)=g\Psi(0)\,.
\end{equation}
Using that, by definition
\begin{equation}
\label{1d5} \int\frac{d^dp}{(2\pi)^d}\,\tilde{\Psi}(p) = \Psi(0)\,,
\end{equation}
and substituting into \eqref{1d4} gives the condition
\begin{equation}\label{eq:Gzero}
\frac1g=\int\frac{d^dp}{(2\pi)^d}\,\frac{1}{p^2/2\mu+E_B}=\int_0^\infty dE\,\frac{\rho_d(E)}{E+E_B}\,,
\end{equation}
where $\rho_d$ is the density of states of the relative motion
\begin{equation}
\label{1d6} \rho_d(E)=\int\frac{d^dp}{(2\pi)^d}\,\delta\Big(E-\frac{p^2}{2\mu}\Big)\propto E^{(d-2)/2}\,.
\end{equation} 
As $E_B\to0$ the right-hand side of \eqref{eq:Gzero} tends to $\int dE\,\rho_d(E)/E$, which diverges at small $E$ for $d\le2$ (as $E_B^{-1/2}$ for $d=1$, logarithmically for $d=2$). For any $g>0$ the condition \eqref{eq:Gzero} then has a solution with small $E_B$. In particular, in $d=1$ the integral is $\frac12\sqrt{2\mu/E_B}$, and~\eqref{eq:Gzero} gives back $E_B=\mu g^2/2$. On the other hand, for $d=3$ the integral stays finite as $E_B\to0$ (with a UV cut-off), and a bound state exists only for $g$ above a critical value. The large density of low-energy states in one dimension is thus what allows an arbitrarily weak attraction to bind.


\section{From the annihilation amplitude to the resonance width}\label{app:amplitude}

This appendix details how the axion width \eqref{eq:Ga} is computed from the decay amplitude to two phonons \eqref{eq:Aa}. This is a standard calculation based on Fermi's golden rule.

\paragraph{Relativistic normalisation.} Fermi's golden rule applies to particle states normalized with the canonical relativistic prescription. Before applying the rule, we therefore need to identify the correctly normalized axion state.

Start from a unit-normalized state, considered on a string of finite length $L$. The corresponding non-relativistic bound state~\eqref{eq:twobody} at rest is
\begin{equation}\label{eq:NRstate}
	|B\rangle_{\rm NR}=\frac1{\sqrt L}\int_0^L d\bar\sigma\int_0^L d\sigma\;\Psi(\sigma)\sum_{A<B}c_{AB}\,\psi_A^\dagger\big(\bar\sigma+\tfrac\sigma2\big)\psi_B^\dagger\big(\bar\sigma-\tfrac\sigma2\big)|0\rangle\,,
\end{equation}
\begin{equation}
	\label{eq:NRstate2} \int_0^L d\sigma\,|\Psi|^2=\sum_{A<B}|c_{AB}|^2=1\,,
\end{equation}
which is normalized such that
\begin{equation}
	\label{BBNR} {}_{\rm NR}\langle B|B\rangle_{\rm NR} = 1 \, .
\end{equation}
In the relativistic normalisation, single-particle states satisfy $\langle P|P'\rangle=2E\,L\,\delta_{PP'}$ (the box version of $2E\,2\pi\delta(P-P')$). In particular, the canonical relativistic zero-momentum state $|B\rangle_{\rm rel}$ is therefore normalized as 
\begin{equation}
	\label{Brel} {}_{\rm rel}\langle B|B\rangle_{\rm rel} = 2EL = 2M_BL\,,
\end{equation}
so that
\begin{equation}
	\label{BB} |B\rangle_{\rm rel} = \sqrt{2M_BL}|B\rangle_{\rm NR} \, .
\end{equation}

We now consider the matrix element~\eqref{eq:OB} for the operator $\mathcal B$ in~\eqref{eq:jacobian}. Since $\mathcal{B}$ is a local operator which annihilates the two fermions at the same point, it acts with Dirac deltas $\delta(\bar{\sigma},\sigma)$ on the state within the integral\footnote{The matrix element is independent of the point $\bar\sigma$ where the bilinear in~\eqref{eq:jacobian} is evaluated. For concreteness, we fix this point to $\bar{\sigma}=0$.} \eqref{eq:NRstate}, so that
\begin{equation}\label{eq:OB-derivation}
	\langle0|\mathcal B|B\rangle_{\rm rel}=\sqrt{2M_BL}\,\frac{\Psi(0)}{\sqrt L}\,\langle0|\mathcal B|\alpha_B\rangle=\sqrt{2M_B}\,\Psi(0)\,\langle0|\mathcal B|\alpha_B\rangle\,,
\end{equation}
where $\langle0|\mathcal B|\alpha_B\rangle$ is the matrix element~\eqref{eq:matrixelement} for the normalized internal state in~\eqref{abbp}. The dependence on $L$ cancels, as it must, and we get~\eqref{eq:OB}. 

\paragraph{Phase space and width.}
Fermi's golden rule states that the decay rate of a particle of mass $M$ at rest into two distinct particles\footnote{There would be  an additional factor $\frac12$ if the two final particles were identical.} with momenta $k_{1,2}$ is given by,
\begin{equation}\label{eq:width-general}
	\Gamma=\frac1{2M}\int d\Phi_2\,|\cA|^2\,,\qquad d\Phi_2=\frac{dk_1^\sigma}{2\pi\,2\omega_1}\frac{dk_2^\sigma}{2\pi\,2\omega_2}\,(2\pi)^2\delta^2(P-k_1-k_2)\,,
\end{equation}
with  
\begin{equation}
	\label{exr1} P=(M,0) \quad,\quad k_{1,2} \equiv (k_{1,2}^t,k_{1,2}^\sigma) \quad,\quad \omega_{1,2} = |k_{1,2}^\sigma|\,,
\end{equation}
and $\cA$ the decay amplitude in relativistic normalisation. The spatial $\delta$-function sets $k_2^\sigma=-k_1^\sigma$, so that $\omega_1=\omega_2=|k_1^\sigma|$, and
\begin{equation}
	\int d\Phi_2=\int\frac{dk_1^\sigma}{4(k_1^\sigma)^2}\,\delta(M-2|k_1^\sigma|)=\sum_{k_1=\pm M/2}\frac12\cdot\frac{1}{4(M/2)^2}=\frac{1}{M^2}\,.
\end{equation}
Substituting this result into \eqref{eq:width-general} finally gives the following expression for the width in terms of the decay amplitude  
\begin{equation}
	\label{GA} \Gamma=\frac{|\cA|^2}{2M^3} \, .
\end{equation} 


\bibliographystyle{JHEP}
\bibliography{refs}
\end{document}